%% file: main.tex
\documentclass[11pt]{article}

\input{preamble}

\begin{document}

    \title{Language Generation Beyond Adversarial Examples}

    \author{
        Debmalya Panigrahi\thanks{Department of Computer Science,
            Duke University, 308 Research Drive, Durham, NC 27708, USA.
            Research supported in part by NSF grant CCF-2329230. Email: \mailto{debmalya@cs.duke.edu}.} \and
        Fan Wei\thanks{Department of Mathematics, Duke University, 120 Science Drive, Durham, NC 27710, USA.
        Research supported by NSF grant MFAI 2601663. Email: \mailto{fan.wei@duke.edu}.}  \and
        Ian Zhang\thanks{Duke University. Email: \mailto{ian.zhang@duke.edu}.}
    }

    \date{November 2026}

    \pagenumbering{gobble}

    \maketitle

    \begin{abstract}
        \input{abstract}
    \end{abstract}

    \clearpage

    \pagenumbering{arabic}

    \section{Introduction}\label{sec:introduction}\input{introduction}

    \section{Preliminaries}\label{sec:prelim}\input{prelim}

    \section{Comparison Between Generation Frameworks}\label{sec:comparison}\input{generation_comparison}

    \section{Active Generation Hierarchy}\label{sec:active}

    In this section, we study the fine-grained view of active generation
    and prove~\Cref{thm:active_main}.

    \subsection{Finite Levels of the Hierarchy}
    \label{sec:active_hierarchy}\input{active_hierarchy}

    \subsection{Active Uniform Generation}\label{sec:active_unbounded}\input{active_unbounded}

    \section{Neutral Generation Hierarchy}\label{sec:neutral}\input{neutral_generation}

    \section{Closing Remarks}\label{sec:closing}\input{closing}

    \section*{AI Usage}

    Some of the main contributions of this paper are the new definitions of active and neutral generation,
    and the complexity hierarchies based on the number of example strings required
    for a generator to output correct strings from the target language.
    These definitions were conceived of by the authors, without using AI.

    Once the definitions were conceived of, we obtained preliminary results for most of the theorems manually.
    For instance, for the main theorem (\Cref{thm:active_main}), we include
    a proof in~\Cref{sec:original_active_hierarchy} that establishes a similar but slightly weaker statement.
    This latter proof was obtained without AI assistance.
    Finally, we used the publicly available ChatGPT models to sharpen the theorems
    and obtain additional auxiliary results, helping complete the picture.
    For example, the theorem in \Cref{sec:original_active_hierarchy} was sharpened
    to \Cref{thm:active_main} using the ChatGPT-6 Astra model.

        {\small
    \bibliographystyle{alphaurl}
    \bibliography{ian}}

    \appendix

    \section{Other Related Work}\label{sec:related}\input{related}

    \section{Original Proof of the Active Generation Hierarchy}\label{sec:original_active_hierarchy}
    \input{active_hierarchy_original}

    \section{Additional Generation Results}\label{sec:omitted}

    \input{active_proofs}

    \subsection{Active Uniform Identification}\label{sec:active_identification}\input{active_identification}

    \section{Density of Active Generation}\label{sec:active_density}\input{active_generation_density}

\end{document}

%% file: preamble.tex
\usepackage{amsmath,amsthm,nicefrac}
\usepackage{amsfonts, amstext}

\usepackage{typearea}
\typearea{14}
\usepackage[font={small,it}]{caption}

\usepackage{setspace}
\usepackage[compact]{titlesec}

\usepackage{enumitem}
\usepackage[breaklinks]{hyperref}
\hypersetup{colorlinks=true,citebordercolor={.6 .6 .6},linkbordercolor={.6 .6 .6},citecolor=blue,urlcolor=black,linkcolor=blue,pagecolor=black}

\usepackage[nameinlink]{cleveref}
\Crefname{algocf}{Algorithm}{Algorithms}
\crefname{algocfline}{line}{lines}
\Crefname{ALC@unique}{line}{lines}
\Crefname{invariant}{Invariant}{Invariants}
\Crefname{claim}{Claim}{Claims}
\Crefname{subclaim}{Subclaim}{Subclaims}

\usepackage{epsfig}
\usepackage{amsthm,amssymb}
\usepackage{amsthm,amssymb}

\usepackage{mathrsfs}
\usepackage{xspace}
\usepackage{soul}
\usepackage{latexsym}
\usepackage{bm}

\usepackage{framed}

\usepackage[dvipsnames]{xcolor}
\definecolor{DarkGray}{rgb}{0.66, 0.66, 0.66}
\definecolor{DarkPowderBlue}{rgb}{0.0, 0.2, 0.6}
\definecolor{fluorescentyellow}{rgb}{0.8, 1.0, 0.0}

\usepackage[ruled,vlined,linesnumbered,algonl]{algorithm2e}
\SetEndCharOfAlgoLine{}
\SetKwComment{Comment}{\footnotesize$\triangleright$\ }{}

\SetCommentSty{mycommfont}

\usepackage{thmtools,thm-restate}

\usepackage{algorithmic}
\usepackage{mathtools}

\allowdisplaybreaks

\sethlcolor{fluorescentyellow}

\newcommand{\initOneLiners}{\setlength{\itemsep}{0pt}
    \setlength{\parsep }{0pt}
    \setlength{\topsep }{0pt}
}

\newtheorem{theorem}{Theorem}[section]
\newtheorem{lemma}[theorem]{Lemma}
\newtheorem{claim}[theorem]{Claim}

\newtheorem{corollary}[theorem]{Corollary}

\theoremstyle{definition}
\newtheorem{definition}[theorem]{Definition}

\theoremstyle{remark}

\makeatletter
\renewcommand{\theinvariant}{(I\@arabic\c@invariant)}
\makeatother

\newcommand{\floor}[1]{\left\lfloor #1 \right\rfloor}
\newcommand{\ceil}[1]{\left\lceil #1 \right\rceil}

\newcommand{\mailto}[1]{\href{mailto:#1}{\texttt{#1}}}

\DeclareMathOperator*{\argmin}{arg min}

\newcommand{\NN}{\mathbb N}

\newcommand{\abs}[1]{\left\lvert #1 \right\rvert}

\newcommand{\Adv}{\mathsf{Adv}}
\newcommand{\Neu}{\mathsf{Neu}}
\newcommand{\Act}{\mathsf{Act}}
\newcommand{\All}{\mathsf{All}}
\newcommand{\AdvR}{\Adv_{\mathsf{R}}}
\newcommand{\AdvNR}{\Adv_{\mathsf{NR}}}
\newcommand{\NeuR}{\Neu_{\mathsf{R}}}
\newcommand{\NeuNR}{\Neu_{\mathsf{NR}}}
\newcommand{\ActR}{\Act_{\mathsf{R}}}
\newcommand{\ActNR}{\Act_{\mathsf{NR}}}

\newcommand{\SC}{\mathcal C}

\newcommand{\SG}{\mathcal G}

\newcommand{\tst}{t^\star}

\newcommand{\nst}{n^\star}
\newcommand{\jst}{j^\star}

\usepackage{tikz}
\usetikzlibrary{arrows.meta,positioning,calc}

\DeclareMathOperator{\ct}{ct}

%% file: abstract.tex
Building on classical work of Gold~\cite{Gol67} and Angluin~\cite{Ang80,Ang80a},
Kleinberg and Mullainathan~\cite{KM24} recently introduced the framework of language generation in the limit,
initiating the theoretical study of how an
algorithm can learn to generate valid strings from an unknown language based only on observed examples.
This has already led to a rich literature for this problem.
Existing work has focused on the worst-case setting, where example strings
are presented to the algorithm by an adversary. In contrast, one expects that in many real environments,
examples are generated in a neutral, or in some cases, even helpful environment for the generator.
Motivated by this, we introduce two new models of language generation that capture non-adversarial environments:
\emph{active} generation, where the examples are presented in best-case order to the generator,
and \emph{neutral} generation, where the order is fixed and independent of the target language.

Our main contributions are two-fold:
\begin{itemize}
    \item We give a full inclusion-hierarchy of language generation in the three models:
    active, neutral, and adversarial.
    We show that while adversarial generation is unaffected by whether the generator is allowed to repeat strings,
    this is a key distinguishing factor in the case of active and neutral generation.
    In fact, with repetition allowed, we show that {\em every} language collection can be actively generated.
    \item 
    To obtain a finer-grained understanding of these generation models,
    we define the {\em complexity} of generation as the number of examples required
    before a generator can correctly generate from the target language.
    Using this complexity measure, we leverage Ramsey theory to obtain strict hierarchies for both
    active and neutral generation, also showing how these hierarchies are affected by string repetition in the output.
\end{itemize}
Our results demonstrate that the order in which examples are presented
fundamentally influences the power of language generation,
which draws parallels to a long line of work in inductive inference on the role of data presentation in learning.

%% file: introduction.tex
The recent success of large language models has renewed interest in the fundamental question of language generation: {\em how can an algorithm learn to produce valid strings from an unknown language based on observed examples?} While practical language models are typically studied through empirical and statistical lenses, there has also been growing interest in studying formal frameworks that capture the core challenges of language generation in an idealized setting. A key milestone in this direction was the introduction of the {\em language generation in the limit} framework by Kleinberg and Mullainathan~\cite{KM24}, a generative analogue of the older framework of language {\em identification} in the limit by Gold~\cite{Gol67} and Angluin~\cite{Ang80a,Ang80}. In this framework, an algorithm observes an infinite sequence of strings from an unknown target language $K$ belonging to a collection $\SC$. After each observed example, it must generate a previously unseen string. The algorithm achieves language generation in the limit if it eventually produces only correct unseen strings from $K$ after finitely many errors. In a surprising result, \cite{KM24} showed that any countable collection of languages can be generated in the limit. This result has led to intense research activity in this area in the last couple of years~\cite{KW25,KW26,BPZ26,LZ26,KMV25,KMV26,MVYZ26a,CP25,CP26,PRR25,RR25,LRT25,LRT26}.
We discuss further related work in this line of research in \Cref{sec:related}.

This literature has focused on the adversarial setting, where the examples from the target language are presented in worst-case order. In contrast, in many real environments, one expects the examples to be presented in an order that is agnostic, or in some cases, even helpful for the generator. To this end, we introduce two natural learning environments in this paper: {\em active} and {\em neutral} language generation. In active generation, the environment actively assists the learner by presenting examples in the best-case order for the learner. In contrast, in the neutral setting, examples are presented according to a fixed global ordering that is independent of the target language.

Our two models have close parallels in classical inductive inference and learning theory.
The active model bears a strong resemblance to teacher-student frameworks,
in which a knowledgeable teacher selects examples so as to facilitate learning~\cite{SM90,GK95,ZLHZ11}.
However, unlike traditional teaching models, whose goal is identification of the target concept,
active generation only requires the learner to eventually produce valid strings from the target language.
In this sense, active generation can be viewed as a teaching model
whose objective is generation rather than identification.
In a similar vein, the neutral model is related to the study of canonical texts in learning in the limit.
Classical inductive inference distinguishes between arbitrary presentations of a language and canonical presentations,
in which examples are revealed according to a fixed ordering
independent of the target language~\cite{Gol67,AS83,PF91,LZ96,JS09}.
Our neutral model similarly removes the power of an adversary
without granting the environment the ability to actively assist the learner.
Thus, it serves as a natural intermediate model between adversarial and active generation.

Viewed through this lens, our work extends a long-standing line of inquiry in learning theory concerning the role of data presentation in learning. While previous work on language generation focused on adversarial presentations, our results show that restricting or structuring the presentation process can dramatically alter the power of generation algorithms. In particular, active and neutral generation exhibit qualitatively different behavior from both adversarial generation and from each other.

\subsection{Our Results}

\paragraph{Comparison Between Generation Frameworks.}
We first establish the relative strength of the three frameworks
for language generation: active, neutral, and adversarial.
We distinguish between whether the generator is allowed to repeat strings it has previously output
(in either case the generator cannot output a string previously provided as an example by the adversary).
Our first theorem precisely establishes the containment between these frameworks:
\begin{theorem}
    \label{thm:generation_comparison}
    Let $\Adv$, $\Neu$, and $\Act$ denote language collections
    generatable in the limit in the adversarial, neutral, and active settings respectively,
    with the subscript $\mathsf{R}/\mathsf{NR}$ denoting whether repetition is allowed or not. We show that
    \[
        \AdvNR = \AdvR \subsetneq \NeuNR
        \subsetneq \NeuR \subsetneq \ActNR
        \subsetneq \ActR = \All,
    \]
    where $\All$ denotes the set of all language collections.
\end{theorem}

A surprising conclusion in this theorem is that {\em all} language collections are actively generatable in the
limit, when repetition is allowed. This is essentially because allowing repetition reduces the task of an active
generator to identifying a single correct string from the target language, which it can then repeat until it has
been signaled a second string, and so on.
This makes it particularly interesting to consider the setting without repetition,
where such simplification is not possible.
In contrast, we show that for standard adversarial generation, repetition does not matter at all;
all language collections generatable with repetition are also generatable without repetition.

\paragraph{Complexity Hierarchies.}
Our next contribution is to introduce a fine-grained complexity lens to language generation parameterized by
the {\em number} of example strings required for the generator to start generating correctly from the target language.
We say a language collection is actively (resp., neutrally) $k$-generatable if an active (resp., neutral) generator
only needs $k$ examples to start generating correctly from the target language.
For both active and neutral generation, we establish a strict hierarchy of $k$-generatability
and show that this is robust to the choice of repetition.
Finally, we show that insisting on a finite $k$, no matter how large,
does not include all generatable language collections for both active and neutral generation.

We summarize these results in the next two theorems.

\begin{theorem}[Active generation hierarchy]
    \label{thm:active_main}
    Active language generation admits a strict hierarchy w.r.t.
    the complexity measure of the number of examples required for correct generation.
    Specifically:
    \begin{enumerate}
        \item \label[part]{item:active_hierarchy}
        For every $k \ge 2$, there exists a language collection that is actively $k$-generatable
        without repetition, but is not actively $(k - 1)$-generatable even with repetition.
        \item \label[part]{item:active_uniform}
        There exists a language collection that is actively generatable in the limit without repetition
        but is not actively $k$-generatable for any finite $k$, even with repetition.
    \end{enumerate}
\end{theorem}

\begin{theorem}[Neutral generation hierarchy]
    \label{thm:neutral_intro_hierarchy}
    Neutral language generation admits a strict hierarchy w.r.t.
    the complexity measure of the number of examples required for correct generation.
    Specifically:
    \begin{enumerate}
        \item \label[part]{item:neutral_hierarchy}
        For every $k \ge 2$, there exists a language collection that is neutrally $k$-generatable
        without repetition, but is not neutrally $(k - 1)$-generatable even with repetition.
        \item \label[part]{item:neutral_uniform}
        There exists a countable language collection that is neutrally (and adversarially) generatable in the limit
        without repetition but is not neutrally $k$-generatable for any finite $k$, even with repetition.
    \end{enumerate}
\end{theorem}

\subsection{Technical Overview}
\paragraph{Active Generation.}
The main technical theme in active generation is the use of Ramsey theory
to prove lower bounds. For instance, 
in order to prove a lower bound for active $k$-generation,
we show for a fixed language collection that for every generator,
there is a target language where no ordering of examples can make the generator succeed
in generating from the target language after $k$ examples.
Ramsey theory provides a common tool for obtaining this control over all possible presentations.
Suppose that strings are positive integers, and fix an integer $r \ge 1$.
A theorem of Erd\H{o}s and Hajnal~\cite{EH58}, proved using the infinite Ramsey theorem,
has the following consequence for the generator:
There is an infinite set $M$ such that, after any $r$ distinct examples from $M$ in any order,
the generator outputs either one of those examples or an integer outside $M$.
Thus, no choice or ordering of these examples lets the generator produce an unseen member of $M$.

We apply this principle in two ways.
For the active generation hierarchy in \Cref{thm:active_main},
fix $k \ge 2$ and represent each string by a set of $k$ distinct positive integers.
The theorem lets us choose an infinite set $M$ with the following property:
if the first $k - 1$ distinct examples are subsets of $M$ and the generator's output is also a subset of $M$,
then every integer in that output already occurs in an example.
We construct a target language whose strings are $k$-element subsets of $M$
and in which any two distinct strings share at most one integer.
A correct unseen output must differ from each example, so each example contains at most one of its integers.
The $k - 1$ examples therefore account for at most $k - 1$ of the output's integers,
but the output must contain $k$ integers, all drawn from those examples.

This idea can be extended further, even for an infinite number of examples.
We demonstrate this in proving that there are language collections that cannot
be actively generated in the limit, if repetitions are not allowed. 
Fix a generator and consider the collection of all infinite subsets of $\NN$.
We construct a target language $K = \{h_1, h_2, \dots\}$ one element at a time.
At stage $j$, the Ramsey argument lets us choose $h_j$ and restrict later choices
so that, under every ordering of $K$, the generator cannot correctly output $h_j$ during the first $2j$ examples.
Every correct output during the first $t$ examples must therefore have index $j < t/2$,
leaving fewer than $t/2$ distinct possibilities.
Successfully generating without repetition would require all but a constant number
of the first $t$ outputs to be correct and distinct, contradicting this bound for large $t$.

\paragraph{Neutral Generation.}
In neutral generation, the fixed order allows the algorithm to learn that certain
strings are not present in the target language.
If the adversary outputs a string $x$ which comes later in the fixed order than a string $y$
that has never appeared, the missing string $y$ cannot belong to the language.
Furthermore, this implies that for any string $y$ not belonging to the target language,
the algorithm will learn at some finite time that $y$ does not belong to the target language.

This principle is used in multiple different ways in the paper.
To generate the union of countably many neutrally generatable collections, we list one generator for each collection.
At least one generator succeeds on the language because the language belongs to one of these collections.
We follow the generator with the smallest sum of its position in the list
and the number of its outputs identified as errors,
preferring the earlier generator when sums are equal.
A successful generator makes only finitely many errors, so its sum stays bounded.
Only finitely many positions in the list can have sums this small.
Among those generators, any that make infinitely many errors eventually have sums too large to be selected.
The remaining finitely many generators each make only finitely many errors,
so the resulting algorithm eventually generates correctly.

For the finite neutral hierarchy, we choose two languages with the same first $k - 1$ examples
and no remaining string in common.
An algorithm can neutrally generate after seeing $k$ examples
since the $k$th example belongs to exactly one of the two languages, revealing which language is being enumerated.
However, $k-1$ examples do not suffice because the first $k-1$ examples are the same for both languages.

\paragraph{Roadmap.}
We introduce the basic definitions for active, neutral, and adversarial generation in \Cref{sec:prelim}.
In~\Cref{sec:comparison}, we compare the models with and without repetition
and prove~\Cref{thm:generation_comparison}.
In~\Cref{sec:active}, we establish the active hierarchy in~\Cref{thm:active_main}.
In~\Cref{sec:neutral}, we establish the neutral hierarchy in~\Cref{thm:neutral_intro_hierarchy}.
We conclude in \Cref{sec:closing}.
The appendices contain additional results for generation, identification, and density of generation.

%% file: prelim.tex
Let $U$ be a countably infinite universe of strings.
A \emph{language} is an infinite subset $L \subseteq U$,
and a \emph{language collection} is a family $\SC \subseteq 2^U$.
An \emph{enumeration} of a language $L$ is an infinite sequence $x_1, x_2, x_3, \dots$ of all the strings in $L$.
Throughout the paper, we assume that enumerations contain no repeated strings.
Furthermore, unless stated otherwise,
we assume without loss of generality that the universe $U$ is the
set of positive integers $\NN = \{1, 2, \dots\}$.

Following~\cite{KM24}, a \emph{generator} is an algorithm $G \colon U^\star \to U$ that for any $t \in \NN$,
observes the finite prefix $x_1, \dots, x_t$ of the enumeration and outputs the string $G(x_1, \dots, x_t)$.
We say that the generator is \emph{correct} at time $t$ if
$G(x_1,\ldots,x_t) \in L \setminus \{x_1,\ldots,x_t\}$, that is,
if it outputs an unseen string from the target language.

\subsection{Active Generation}

We begin with the active model, in which the presentation of examples
is chosen to aid the learner.

\begin{definition}[Active generation in the limit]
    A generator $G$ \emph{actively generates} a language collection $\SC$ \emph{in the limit}
    if for every language $L \in \SC$, there exists an enumeration $x_1, x_2, \dots$
    of $L$ and a finite time $\tst$ such that for all $t \ge \tst$,
    \[ G(x_1, \dots, x_t) \in L \setminus \{x_1, \dots, x_t\}. \]

    Equivalently, for every target language, there exists an enumeration
    under which the generator makes only finitely many mistakes.
\end{definition}

Since our focus is on quantitative measures of active generation,
we refine the above notion by considering the time at which the algorithm begins generating correctly.

\begin{definition}[Active $k$-generation]
    Let $k \in \NN$.
    A generator $G$ \emph{actively $k$-generates} a language collection $\SC$ if for every language $L \in \SC$,
    there exists an enumeration $x_1, x_2, \dots$ of $L$ such that for all $t \ge k$,
    \[ G(x_1, \dots, x_t) \in L \setminus \{x_1, \dots, x_t\}. \]

    We say that $\SC$ is \emph{actively $k$-generatable}
    if there exists a generator that actively $k$-generates $\SC$,
    and that $\SC$ is {\em actively uniformly generatable} if it is actively $k$-generatable for some finite $k$.
\end{definition}

The notion of uniform generation, i.e., the algorithm generating correctly after
some universal time independent of the target language and enumeration,
was originally introduced for the adversarial setting by~\cite{LRT25}.
They also considered a weaker notion of non-uniform generation, where the time of correct generation
depends on the target language but not its enumeration.
In both active and neutral generation, non-uniform generation is redundant since there
is a single relevant enumeration for any language.

\subsection{Neutral Generation}

We next define the neutral model.
Here the presentation order is fixed globally and does not depend on the target language.

\begin{definition}[Global ordering]
    The universe $U$ is now augmented with a fixed \emph{global ordering} $\prec$ on its elements.
    Given a language $L \subseteq U$, the ordering $\prec$
    induces a canonical enumeration of $L$ obtained by listing the elements of $L$ according to $\prec$.
\end{definition}

For neutral generation, we view the ordering $\prec$ as being a property of the language collection $\SC$.
When the universe of the collection is $\NN$, we assume that the ordering is
the natural ordering $1 \prec 2 \prec 3 \prec \dotsb$.

\begin{definition}[Neutral generation in the limit]
    A generator $G$ \emph{neutrally generates} a language collection
    $\SC$ \emph{in the limit} if for every language $L \in \SC$,
    the generator $G$ generates correctly in the limit on the
    enumeration of $L$ induced by $\prec$.
\end{definition}

\begin{definition}[Neutral $k$-generation]
    Let $k \in \NN$.
    A generator $G$ \emph{neutrally $k$-generates} a language collection $\SC$
    if for every language $L \in \SC$ and time $t \ge k$,
    \[G(x_1, \dots, x_t) \in L \setminus \{x_1, \dots, x_t\},\]
    where $x_1, x_2, \dots$ is the enumeration of $L$ induced by $\prec$.

    We say that $\SC$ is \emph{neutrally $k$-generatable}
    if there exists a generator that neutrally $k$-generates $\SC$,
    and that it is {\em neutrally uniformly generatable} if it is neutrally $k$-generatable for some finite $k$.
\end{definition}

\subsection{Adversarial Generation}

For comparison, we also recall the adversarial model introduced
in prior work.

\begin{definition}[Adversarial generation in the limit]
    A generator $G$ \emph{adversarially generates} a language collection $\SC$ \emph{in the limit}
    if for every language $L \in \SC$ and every enumeration $x_1, x_2, \dots$ of $L$,
    there exists a finite time $\tst$ such that for all $t \ge \tst$,
    \[G(x_1, \dots, x_t) \in L \setminus \{x_1,\ldots,x_t\}.\]
\end{definition}

The distinction among the three models lies solely in the power of the presentation process.
In the adversarial model, the generator must succeed under every enumeration of the target language.
In the active model, it suffices that there exists a favorable enumeration.
In the neutral model, a single global ordering determines the enumeration of
every language in the collection.

\subsection{Output Repetitions}\label{sec:output_repetitions}

The definitions above allow the algorithm to repeat an output until it appears in the input.
We also study the stronger requirement that each 
successful output from the algorithm must differ from all of its previous outputs.

\begin{definition}[Generation without repetition]
    \label{def:active_k_no_repeat}
    In any of the three models, generation \emph{without repetition} replaces the correctness condition by
    \[
        G(x_1, \dots, x_t) \in L \setminus
        \bigl(\{x_1, \dots, x_t\} \cup \{G(x_1, \dots, x_j) : 1 \le j < t\}\bigr).
    \]
\end{definition}

%% file: generation_comparison.tex
In this section, we prove each of the equality and strict containment statements in~\Cref{thm:generation_comparison}.
We start with the results for active generation and end with the results for adversarial generation.

\subsection{Active Generation}

\subsubsection{Active Generation in the Limit}\label{sec:active_limit}\input{active_generation_in_the_limit}

\subsubsection{Active Generation without Repetition}\label{sec:active_without}\input{generation_without_repetitions}

\subsection{Neutral Generation}

\subsubsection{From Neutral to Active Generation}\label{sec:neutral_to_active}\input{neutral_to_active}

\subsubsection{Repetitions in Neutral Generation}\label{sec:neutral_repetitions}\input{neutral_repetitions}

\subsubsection{Neutral Generation in the Limit}\label{sec:neutral_limit}\input{neutral_union}

\subsection{Adversarial Generation without Repetition}\label{sec:no_repeat_adversarial}\input{no_repeat}

%% file: active_generation_in_the_limit.tex
We first show that $\ActR = \All$.

\begin{theorem}
    \label{thm:active_limit}
    Any (possibly uncountable) collection $\SC$ can be actively generated in the limit with repetition.
\end{theorem}
\begin{proof}
    Let $\SC$ be an arbitrary collection and $K = \{y_1 < y_2 < \dots \} \in \SC$ be an arbitrary target language.
    We first begin by describing the algorithm.
    Given any time $t$ and sequence of adversary strings $x_1$, $x_2$, \dots, $x_t$, define
    \[D_t = \{j \in \{2, \dots, t\} \mid x_{j} < x_{j-1}\}\]
    to be the set of \emph{descent times} at which the adversary's output is smaller than its previous output.
    If $D_t = \emptyset$, then the algorithm outputs an arbitrary string.
    Otherwise, let $D_t = \{d_1 < d_2 < \dots < d_m\}$, and set $d_0 = 0$.
    The algorithm outputs
    \[G(x_1, \dots, x_t) = d_m - d_{m-1} - 1.\]

    We now show that there exists an adversary enumeration for which the algorithm eventually generates correctly.
    The adversary will proceed over an infinite number of stages, where in each stage,
    the adversary signals a single new string to the algorithm.
    During every time in stage $i$, the algorithm will output the string that was signaled in stage $i-1$.
    Then after the conclusion of stage $i$, the algorithm will begin outputting the string signaled
    in stage $i$.

    We now describe the first stage.
    The adversary will signal the string $s_1 = y_1$ and the first stage will last for $y_1 + 1$ timesteps.
    For the first $y_1$ time steps, the adversary outputs
    \[x_1 = y_3,\ x_2 = y_4,\ \dots,\ x_{y_1} = y_{y_1 + 2},\]
    followed by $x_{y_1 + 1} = y_2$.
    Thus, the first descent occurs at time $d_1 = y_1 + 1$,
    and the algorithm begins outputting $d_1 - d_0 - 1 = y_1 = s_1$ starting from time $d_1$.

    Inductively, suppose that stage $i-1$ has ended at time $d_{i-1}$ and
    the currently signaled string is $s_{i-1}$.
    Also suppose that the set of strings enumerated by the adversary is exactly
    $\{y_1, y_2, \dots, y_{n_{i-1}}\} \setminus \{s_{i-1}\}$ for some $n_{i-1}$.
    Note that this holds after stage $1$ with $n_1 = y_1 + 2$ and $s_1 = y_1$.

    In stage $i$, we will signal the string $s_i = y_{n_{i-1} + 1}$.
    The adversary presents $s_i$ many new strings
    \[x_{d_{i-1} + 1} = y_{n_{i-1} + 2},\ x_{d_{i-1} + 2} = y_{n_{i-1} + 3},\ \dots,
    \ x_{d_{i-1} + s_i} = y_{n_{i-1} + s_i + 1}\]
    in increasing order.
    We then conclude stage $i$ by presenting the previous signal $x_{d_{i-1} + s_i + 1} = s_{i-1}$.
    Since this last string $s_{i-1}$ is smaller than the previous string $y_{n_{i-1} + s_i + 1}$,
    we have $d_i = d_{i-1} + s_i + 1$,
    so the algorithm begins outputting $d_i - d_{i-1} - 1 = s_i$.

    Note that after the end of stage $i$, the adversary has output all strings
    among $y_1$, \dots, $y_{n_{i-1} + s_i + 1}$ except $s_i$, so the inductive
    hypothesis holds with $n_i = n_{i-1} + s_i + 1$.
    It is clear that this sequence of adversary outputs has no repetitions.
    Furthermore, since $n_i$ and $s_i$ increase after every stage,
    the adversary eventually enumerates every string in the target language as desired.

    We now claim that all of the algorithm outputs are correct after time $\tst = d_1$.
    By construction, the descent times $d_1 < d_2 < \dots$ are exactly the
    ending times of each stage.
    Thus at some arbitrary time $t \ge d_1$ with $d_i \le t < d_{i+1}$,
    the algorithm outputs $d_i - d_{i-1} - 1 = s_i$.
    Again by construction, the signal $s_i$ belongs to the target language,
    and has not yet appeared in the enumeration, so the algorithm's output is correct
    at all times $t \ge d_1$.
    Since $d_1 = y_1 + 1$ is finite, the algorithm actively generates in the limit.
\end{proof}

In~\Cref{sec:active_density}, we show that the above algorithm
also generates with lower density $1$ for every language collection.

%% file: generation_without_repetitions.tex
The algorithm presented in~\Cref{thm:active_limit} relies on repetition by
repeatedly outputting a string that it knows to be correct during each stage.
We now show that repetitions are necessary in order for an algorithm to actively generate
from every language collection.
Since $\ActNR \subseteq \ActR$, this shows that $\ActNR \subsetneq \ActR$.

\begin{theorem}
    \label{thm:active_no_repetitions}
    There exists a collection that is not actively generatable in the limit without repetition.
\end{theorem}

Let $\SC$ be the collection of all infinite subsets of $\NN$ and let $G$ be an arbitrary algorithm.
We will show that $G$ cannot actively generate in the limit without repetition for $\SC$.
We first introduce the following lemma, which is a consequence of a theorem of Erd\H{o}s and Hajnal~\cite{EH58}.
For an infinite set $X \subseteq \NN$ and integer $r \ge 1$,
write $X^r_{\neq}$ for the set of ordered $r$-tuples of distinct elements of $X$.
\begin{lemma}
    \label{lem:finite_free_set}
    Let $X \subseteq \NN$ be infinite and let $\SG$ be a finite collection of functions with range $\NN$.
    Each $g \in \SG$ has some positive arity $r(g)$ and domain $X^{r(g)}_{\neq}$.
    Then there exists an infinite set $Y \subseteq X$ such that for every $g \in \SG$
    and every tuple $(y_1, \dots, y_{r(g)}) \in Y^{r(g)}_{\neq}$, we have
    \[g(y_1, \dots, y_{r(g)}) \notin Y \setminus \{y_1, \dots, y_{r(g)}\}.\]
\end{lemma}
\begin{proof}
    Let $m = \abs{\SG}$ and list its functions as $g_1$, \dots, $g_m$.
    We construct nested infinite sets $X = Z_0 \supseteq Z_1 \supseteq \dots \supseteq Z_m$.
    At stage $i$, we require the lemma's condition to hold for the first $i$ functions
    with the set $Z_i$ witnessing the set $Y$.
    That is, on any tuple of distinct inputs from $Z_i$, each of the first $i$ functions
    must return either one of those inputs or an integer outside $Z_i$.
    At each step, we find an infinite subset of $Z_i$ satisfying the condition for the next function.

    To carry out each step, we use the following result of Erd\H{o}s and Hajnal~\cite[Theorem~10]{EH58}.
    Let $V$ be an infinite set and let $a$, $b$ be positive integers.
    Suppose that $\Phi \colon \binom{V}{a} \to 2^V$ satisfies
    $\Phi(A) \cap A = \emptyset$ and $\abs{\Phi(A)} \le b$ for every $A \in \binom{V}{a}$.
    Then there is an infinite set $B \subseteq V$ such that $\Phi(A) \cap B = \emptyset$
    for every $A \in \binom{B}{a}$.

    Suppose $1 \le i \le m$ and $Z_{i-1}$ has been constructed for the first $i - 1$ functions.
    Write $q_i = r(g_i)$ for the arity of the next function $g_i$.
    To account for all input orderings, define for each $S \in \binom{Z_{i-1}}{q_i}$,
    \[
        F_i(S) = \{g_i(z_1, \dots, z_{q_i}) \mid (z_1, \dots, z_{q_i}) \text{ is an ordering of } S\}
        \cap (Z_{i-1} \setminus S).
    \]
    Each $F_i(S)$ is disjoint from $S$ and has at most $q_i!$ elements.
    Apply the quoted theorem with $V = Z_{i-1}$, $a = q_i$, $b = q_i!$, and $\Phi = F_i$.
    It gives an infinite set $Z_i \subseteq Z_{i-1}$ such that
    $F_i(S) \cap Z_i = \emptyset$ for every $S \in \binom{Z_i}{q_i}$.
    By the definition of $F_i$, this is precisely the required condition for $g_i$ on $Z_i$.

    Any tuple of distinct inputs from $Z_i$ is also a tuple of distinct inputs from $Z_{i-1}$.
    For a previously handled function, the output is therefore either one of those inputs
    or an integer outside $Z_{i-1}$, which also lies outside $Z_i$.
    Hence the conditions for $g_1$, \dots, $g_{i-1}$ remain valid on $Z_i$.
    Thus $Z_i$ satisfies the condition for the first $i$ functions, completing the construction step.
    After all $m$ steps, $Y = Z_m$ is infinite and satisfies the condition for every function in $\SG$.
\end{proof}

We now prove~\Cref{thm:active_no_repetitions} using~\Cref{lem:finite_free_set}.

\begin{proof}[Proof of \Cref{thm:active_no_repetitions}]
    Let $\SC = \{L \subseteq \NN \mid \abs{L} = \infty\}$ and
    fix an arbitrary algorithm $G \colon \NN^\star_{\neq} \to \NN$.
    We say that a sequence is \emph{injective} if it contains no repeated elements.
    We will construct an infinite language $K = \{h_1, h_2, h_3, \dots\}$
    such that no enumeration of $K$ makes $G$ eventually correct without algorithm repetition.
    The construction will ensure the following diagonal property: for every $j \in \NN$,
    \begin{equation}
        \label{eq:no_rep_diagonal}
        \text{if } \sigma \text{ is an injective sequence in } K \setminus \{h_j\}
        \text{ with } 1 \le \abs{\sigma} \le 2j,
        \text{ then } G(\sigma) \neq h_j.
    \end{equation}
    In words, $h_j$ cannot be generated from any short input sequence
    unless $h_j$ has already appeared in that sequence.

    We recursively construct the elements $h_1$, $h_2$, \dots\ together with nested infinite reservoirs
    $R_1 \supseteq R_2 \supseteq R_3 \supseteq \dotsb$, starting with $R_1 = \NN$.
    Suppose that $h_1$, \dots, $h_{j-1}$ and an infinite reservoir $R_j$ have already been constructed
    so that $R_j \cap \{h_1, \dots, h_{j-1}\} = \emptyset$.
    Let $P_j = \{h_1, \dots, h_{j-1}\}$.

    We now consider all short templates of length at most $2j$.
    A template with arity $r$ is a finite sequence $\tau = (\tau_1, \dots, \tau_m)$ with $1 \le m \le 2j$,
    where each entry is either a fixed element of $P_j$ or a placeholder from
    $\{v_1, \dots, v_r\}$.
    We require each placeholder $v_{\ell}$ to appear exactly once,
    and we require each fixed element of $P_j$ to appear at most once.
    Thus, after substituting distinct elements of $R_j$ for the placeholders,
    the resulting sequence consists of distinct elements.
    There are only finitely many such templates.

    Each template $\tau$ with arity $r$ defines a function $g_{\tau} \colon (R_j)^{r}_{\neq} \to \NN$ as follows.
    Given distinct elements $y_1, \dots, y_r \in R_j$, replace each placeholder $v_{\ell}$ by $y_{\ell}$
    and apply $G$ to the resulting sequence.
    The value of $g_{\tau}(y_1, \dots, y_r)$ is this output of $G$.

    Apply \Cref{lem:finite_free_set} to the finite collection of template functions $g_{\tau}$.
    We obtain an infinite set $S_j \subseteq R_j$ such that for every template $\tau$
    and every tuple $(y_1, \dots, y_r) \in (S_j)^r_{\neq}$, we have
    \begin{equation}
        \label{eq:free_at_stage}
        g_{\tau}(y_1, \dots, y_r) \notin S_j \setminus \{y_1, \dots, y_r\}.
    \end{equation}

    Let
    \[E_j = \{G(\sigma) \mid \sigma \text{ is an injective sequence in } P_j
        \text{ and } 1 \le \abs{\sigma} \le 2j\}.\]
    Since $E_j$ is finite and $S_j$ is infinite, choose $h_j \in S_j \setminus E_j$.
    Then choose an infinite set $R_{j+1} \subseteq S_j \setminus \{h_j\}$.
    This completes the recursive construction.
    The elements $h_1$, $h_2$, \dots\ are distinct because all later elements are chosen from reservoirs
    that exclude all earlier elements.
    Hence $K = \{h_j \mid j \in \NN\}$ is an infinite subset of $\NN$.

    We now verify \Cref{eq:no_rep_diagonal}.
    Fix $j \in \NN$, and let $\sigma$ be an injective sequence in $K \setminus \{h_j\}$
    with $1 \le \abs{\sigma} \le 2j$.
    Every entry of $\sigma$ is either an old element in $P_j$ or a later element in
    $\{h_{j+1}, h_{j+2}, \dots\}$.
    By construction, every later element lies in $R_{j+1} \subseteq S_j$.
    If $\sigma$ uses only elements of $P_j$, then $G(\sigma) \in E_j$.
    Since $h_j \notin E_j$, this gives $G(\sigma) \neq h_j$.

    Otherwise let $y_1 < \dotsb < y_r$ be the entries of $\sigma$ that lie in $R_{j+1}$.
    Replace these entries by placeholders $v_1$, \dots, $v_r$, leaving the entries from $P_j$ fixed.
    This gives one of the templates considered at stage $j$.
    For the corresponding template function $g_{\tau}$, we have
    \[g_{\tau}(y_1, \dots, y_r) = G(\sigma).\]
    Since $y_1, \dots, y_r \in R_{j+1} \subseteq S_j$, \Cref{eq:free_at_stage} implies
    \[G(\sigma) \notin S_j \setminus \{y_1, \dots, y_r\}.\]
    But $h_j \in S_j$, and no $y_{\ell}$ equals $h_j$ because $R_{j+1} \subseteq S_j \setminus \{h_j\}$.
    Therefore $G(\sigma) \neq h_j$.
    This proves \Cref{eq:no_rep_diagonal}.

    It remains to show that no enumeration of $K$ can make $G$ succeed.
    Let $x_1$, $x_2$, \dots\ be an arbitrary enumeration of $K$ without repetition,
    and write $b_t = G(x_1, \dots, x_t)$.
    Suppose for contradiction that there exists a finite time $N_0$ such that for every $t \ge N_0$,
    \begin{equation}
        \label{eq:no_rep_success}
        b_t \in K \setminus
        \left(\{x_1, \dots, x_t\} \cup \{b_s \mid 1 \le s < t\}\right).
    \end{equation}

    Fix $t \ge N_0$.
    Since $b_t \in K$, write $b_t = h_j$ for some $j \in \NN$.
    The condition $b_t \notin \{x_1, \dots, x_t\}$ implies that
    $(x_1, \dots, x_t)$ is an injective sequence in $K \setminus \{h_j\}$.
    If $t \le 2j$, then \Cref{eq:no_rep_diagonal} gives
    $G(x_1, \dots, x_t) \neq h_j$, contradicting $b_t = h_j$.
    Thus every successful no-repeat output $h_j$ at time $t \ge N_0$ must satisfy
    \begin{equation}
        \label{eq:index_bound}
        t > 2j.
    \end{equation}

    Now fix any $T \ge N_0$.
    By \Cref{eq:index_bound}, every output $b_t$ with $N_0 \le t \le T$ belongs to the finite set
    $\{h_j \mid j < T/2\}$, which has size at most $\ceil{T/2}$.
    On the other hand, \Cref{eq:no_rep_success} implies that the outputs
    $b_{N_0}$, $b_{N_0+1}$, \dots, $b_T$ are pairwise distinct.
    Therefore
    \[
        T - N_0 + 1 \le \ceil{T/2}
    \]
    for every $T \ge N_0$,
    which is impossible for sufficiently large $T$.

    We have shown that $G$ does not eventually generate correctly
    on an arbitrary enumeration $x_1, x_2, \dots$ of $K$,
    which implies that the collection $\SC$ is not
    actively generatable in the limit without algorithm repetition.
\end{proof}

%% file: neutral_to_active.tex
We now turn towards neutral generation.
We first show that $\NeuR \subseteq \ActNR$.
In fact, we show the strongest possible statement that every collection that is neutrally
generatable in the limit with repetition is actively $1$-generatable without repetition.

\begin{theorem}
    \label{thm:neutral_to_active}
    Every language collection that is neutrally generatable in the limit with repetition
    is also actively $1$-generatable without repetition.
\end{theorem}
\begin{proof}
    Let the globally ordered universe be $\NN$, and let $G$ neutrally generate the collection $\SC$.
    We construct an algorithm $H$ that actively $1$-generates the collection $\SC$.
    At a high level, we will encode the integers that the active algorithm should output through our choice of examples.
    We split the universe $\NN$ into a sequence of consecutive \emph{intervals} $B_0$, $B_1$, \dots.
    Then, each interval $B_j$ will be associated with a pair of integers.
    When the adversary presents a string from an interval $B_j$ on an odd-numbered round,
    the algorithm will output the two integers associated with $B_j$ on that round and the following round.

    To construct the intervals, we bound the outputs of $G$ on increasing sequences of integers at most $n$.
    For every integer $n \ge 0$, define
    \[
        F(n) = \max\bigl(\{n + 1\} \cup
        \{G(s) : s \text{ is a nonempty increasing sequence drawn from } [n]\}\bigr).
    \]
    Note that $F(n)$ is finite and $F(n) > n$.

    For any language $L \in \SC$, let $s_n$ list the integers in $L \cap [n]$ in increasing order.
    These lists are initial segments of the neutral enumeration of $L$.
    Since $G$ neutrally generates in the limit,
    there is some finite $\nst$ such that $G(s_n)$ is a correct unseen string for all $n \ge \nst$.
    For all such $n$, every integer in $L$ at most $n$ already appears in $s_n$,
    so $G(s_n)$ must be greater than $n$.
    The definition of $F(n)$ also bounds $G(s_n)$ from above.
    Thus, for all $n \ge \nst$,
    \begin{equation}
        \label{eq:gsn}
        G(s_n) \in L \cap \{n + 1, \dots, F(n)\}.
    \end{equation}

    Set $a_0 = 0$ and $a_{j+1} = F(a_j)$ for $j \ge 0$,
    and define the integer intervals $B_j = \{a_j + 1, \dots, a_{j+1}\}$.
    Since $F(n) > n$, these intervals partition $\NN$.
    \Cref{eq:gsn} implies that there is some finite $\jst$ where for all $j \ge \jst$,
    we have $G(s_{a_j}) \in L \cap \{a_j + 1, \dots, F(a_j)\} = L \cap B_j$.
    Thus, the language $L$ contains an element of $B_j$ for all but finitely many intervals $B_j$.
    Furthermore, the intervals $B_j$ depend only on $G$ and have this property for every language $L \in \SC$.

    Now arbitrarily associate each interval $B_j$ with an ordered pair of positive integers $(u, v)$
    such that each pair $(u, v)$ is associated with infinitely many intervals.
    Define the active algorithm $H$ as follows.
    For each $r \ge 1$, on round $2r - 1$, let $(u, v)$ be the pair associated with the interval
    containing the new example from the adversary.
    The algorithm outputs $u$ on round $2r - 1$ and $v$ on round $2r$.

    Fix a language $L \in \SC$ and its corresponding $\jst$ from above.
    We construct an enumeration of $L$ two examples at a time.
    Before round $2r - 1$, let $w$ be the least integer in $L$ that has not yet appeared as an example.
    Choose distinct $u$, $v \in L$ that differ from $w$ and from every earlier input and output.
    This is possible because $L$ is infinite and only finitely many integers have been excluded.

    Choose an interval $B_j$ associated with $(u, v)$ such that $j \ge \jst$
    and $a_j$ is larger than $u$, $v$, $w$, and every earlier input and output.
    Such a $j$ exists because $(u, v)$ is associated with infinitely many intervals
    and the endpoints $a_j$ increase without bound.
    Since $j \ge \jst$, we have $L \cap B_j \neq \varnothing$.
    Choose $x \in L \cap B_j$ and present $x$ on round $2r - 1$ and $w$ on round $2r$.
    By the definition of $H$, its outputs on these rounds are $u$ and $v$, respectively.

    Both outputs belong to $L$ and differ from each other and all earlier inputs and outputs.
    They also differ from $x$ and $w$, so neither has been presented when it is output.
    The two new examples belong to $L$ and are distinct from each other and all earlier examples.
    Every string of $L$ is eventually enumerated by the adversary,
    since every even-numbered round presents its least member not yet presented.
    Thus $H$ actively $1$-generates without repetition.
\end{proof}

We have established that $\NeuR \subseteq \ActNR$.
To see that $\NeuR \neq \ActNR$, \cref{item:active_hierarchy} of \Cref{thm:active_main}
implies that there is a collection $\SC$ that is actively $2$-generatable without repetition,
but is not actively $1$-generatable with repetition.
If $\SC$ were neutrally generatable in the limit with repetition,
\Cref{thm:neutral_to_active} would imply that $\SC$
is also actively $1$-generatable without repetition, a contradiction.
Thus, $\SC$ is actively generatable without repetition,
but not neutrally generatable with repetition, implying $\NeuR \subsetneq \ActNR$.
The proof of \Cref{thm:active_main} is given in \Cref{sec:active}.

%% file: neutral_repetitions.tex
We now show that there is a collection that is neutrally generatable with repetition,
but is not neutrally generatable without repetition.
Since $\NeuNR \subseteq \NeuR$, this will establish that $\NeuNR \subsetneq \NeuR$.

\begin{theorem}
    \label{thm:neutral_repetition_separation}
    There exists a language collection that is neutrally $1$-generatable with repetition
    but is not neutrally generatable in the limit without repetition.
\end{theorem}
\begin{proof}
    Let the universe consist of all finite binary strings $p$
    and the strings $p\#$ obtained by appending the symbol $\#$ to them.
    Order these strings first by length.
    Among strings of equal length, the first differing symbol determines their order, using $0 < 1 < \#$.
    For each infinite binary sequence $\alpha$, let $p_n$ consist of its first $n$ bits, with $p_0$ empty,
    and define
    \[
        L_\alpha = \{p_n, m_n : n \ge 0\},
        \qquad m_n = p_n\#.
    \]
    The collection $\SC$ is the set of languages $L_{\alpha}$
    for all infinite binary sequences $\alpha$.
    The neutral enumeration of each $L_\alpha$ is
    \[
        p_0,\ p_1,\ m_0,\ p_2,\ m_1,\ p_3,\ m_2,\ p_4,\ m_3,\ \dots.
    \]
    Indeed, $p_n$ and $m_{n-1}$ both have length $n$, and $p_n$ comes first because $0 < 1 < \#$.
    We now show that $\SC$ is neutrally $1$-generatable with repetition.
    Consider the algorithm that appends $\#$ to the longest binary string
    observed so far and outputs the resulting string.
    After the first example $p_0$, it outputs $m_0$.
    For $n \ge 1$, after observing $p_n$, it outputs $m_n$.
    The next example after $p_n$ is $m_{n-1}$.
    After seeing $m_{n-1}$, the string $m_n$ still has not appeared and the algorithm can output it again.
    Each output therefore belongs to the target language and has not appeared as an example,
    implying that the algorithm neutrally $1$-generates with repetition.

    We now show that $\SC$ cannot be neutrally generated in the limit without repetition.
    Fix an arbitrary algorithm $H$.
    We construct a language $L_{\alpha}$ by iteratively constructing
    the bits of $\alpha$ one at a time.
    Choose its first bit arbitrarily.
    Suppose the first $n$ bits have been chosen, so $p_n$ is fixed.
    This determines all examples up to and including $m_{n-1}$ in the neutral enumeration.
    In particular, this determines the outputs of the algorithm
    after seeing the consecutive examples $p_n$ and $m_{n-1}$;
    denote those two algorithm outputs by
    $A_n = H(p_0, p_1, m_0, \dots, p_n)$ and $B_n = H(p_0, p_1, m_0, \dots, p_n, m_{n-1})$.

    After the example $p_n$, the only unseen strings guaranteed to belong to the target language
    regardless of the remaining bits are $m_{n-1}$ and $m_n$.
    After the next example $m_{n-1}$, only $m_n$ remains unseen among these strings.
    We will choose the next bit to force an incorrect output unless
    \begin{equation}
        \label{eq:neutral_binary}
        A_n \in \{m_{n-1}, m_n\}
        \qquad\text{and}\qquad B_n = m_n.
    \end{equation}
    If~\eqref{eq:neutral_binary} fails, let $z$ be an output that violates its condition.
    Either $z$ is already incorrect regardless of the remaining bits,
    or $z$ begins with $p_n b$ for a bit $b \in \{0, 1\}$.
    In the latter case, choose $1 - b$ as the next bit of $\alpha$, making $z \notin L_\alpha$.
    When both displayed conditions hold, or the selected output is already incorrect,
    choose the next bit to be $0$.
    Repeating these choices defines $\alpha$ and hence a language $L_\alpha \in \SC$.

    Suppose $H$ eventually generates correctly without repetition for the language $L_\alpha$.
    Since each failure of \eqref{eq:neutral_binary} forces an incorrect output,
    both conditions must hold for every sufficiently large $n$.
    Applying the condition on $B_n$ also at $n - 1$, we obtain
    \[
        B_{n-1} = m_{n-1},\qquad
        A_n \in \{m_{n-1}, m_n\},\qquad
        B_n = m_n.
    \]
    These are three consecutive outputs taking only two possible values, so one repeats an earlier output.
    Such repetitions occur for arbitrarily large $n$, contradicting generation in the limit without repetition.
\end{proof}

%% file: neutral_union.tex
We next show that $\AdvR \subsetneq \NeuNR$.
To do this, we first show that neutral generatability
(both with or without repetition) is closed under countable unions.
Since adversarial generation in the limit is not closed under finite unions~\cite{HKMV25,BPZ26},
this will give a separation between $\AdvR$ and $\NeuNR$.
We first show that neutral generation with repetition is closed under countable union.

\begin{theorem}
    \label{thm:neutral_union}
    Let $\SC_1$, $\SC_2$, \dots\ be a countable sequence of language collections over the same universe
    $U$ with the same global ordering $u_1 \prec u_2 \prec \dotsb$.
    Suppose that each $\SC_i$ is neutrally generatable in the limit with repetition.
    Then the union
    \[\SC = \bigcup_{i=1}^{\infty} \SC_i\]
    is also neutrally generatable in the limit with repetition.
\end{theorem}
\begin{proof}
    For each $i \in \NN$, let $G_i$ be an algorithm that neutrally generates $\SC_i$ in the limit.
    We will construct an algorithm $G$ for $\SC$.
    For an input sequence $x_1$, $x_2$, \dots, define $S_t = \{x_1, \dots, x_t\}$.
    Also, for each $i, t \in \NN$, let $z_{i, t} = G_i(x_1, \dots, x_t)$
    be the string that algorithm $i$ would have output at time $t$.

    At some time $t$, we will consider the outputs of each $G_i$ for every time $j \le t$.
    We say that a past output $z_{i,j}$ is \emph{refuted by time $t$} if either $z_{i,j} \in S_j$,
    or $z_{i,j} \prec x_t$ and $z_{i,j} \notin S_t$.
    The first condition says that $G_i$ output a string that had already been seen at time $j$.
    The second condition says that by time $t$, the input has passed $z_{i,j}$ in the global ordering
    and $z_{i,j}$ has not appeared.

    Let
    \[m_i(t) = \abs{\{j \le t \mid z_{i,j}\text{ is refuted by time }t\}}.\]
    At time $t$, the algorithm $G$ chooses an index
    \[i_t \in \argmin_{i \in \NN} \bigl(i + m_i(t)\bigr),\]
    breaking ties by the smallest index, and outputs
    $G(x_1, \dots, x_t ) = G_{i_t}(x_1, \dots, x_t)$.

    We now prove that $G$ neutrally generates $\SC$ in the limit.
    Fix an arbitrary target language $K \in \SC$, and let
    $x_1$, $x_2$, \dots\ be the neutral enumeration of $K$ induced by $\prec$.
    For this fixed target language, define the true mistake set of $G_i$ by
    \[E_i = \{t \in \NN \mid G_i(x_1, \dots, x_t) \notin K \setminus S_t\}.\]
    If some time $t$ is not in the true mistake set $E_i$,
    then the output $z_{i,t}$ will never be refuted.
    Conversely, if $t \in E_i$, then either $z_{i,t} \in S_t$
    and the output is immediately refuted, or $z_{i,t} \notin K$.
    In the latter case, the input eventually passes $z_{i,t}$ in the global ordering
    without presenting it, so the output is eventually refuted.
    It follows that if $\abs{E_i} < \infty$, we have $m_i(t) \le \abs{E_i}$ for all time $t$.
    Otherwise, if $\abs{E_i} = \infty$, we have $m_i(t) \to \infty$.

    Since $K \in \SC$, there is some $k \in \NN$ such that $K \in \SC_k$.
    The generator $G_k$ neutrally generates $\SC_k$ in the limit, so $E_k$ is finite.
    Thus the set $I = \{i \in \NN \mid \abs{E_i} < \infty\}$ is nonempty.
    Define
    \[R = \min_{i \in I} \left(i + \abs{E_i} \right),\]
    and choose $p \in I$ to be any index attaining this minimum.
    We have $p + m_p(t) \le p + \abs{E_p} = R$ for every time $t$,
    implying that the algorithm will always select an index $i_t$ with $i_t + m_{i_t}(t) \le R$.

    Now consider any index $i \notin I$.
    If $i > R$, then $i + m_i(t) > R$ for every time $t$.
    If $i \le R$, then $m_i(t) \to \infty$, so eventually $i + m_i(t) > R$.
    There are only finitely many indices $i \le R$,
    so there is a finite time $T_1$ after which only indices within $I$ have score at most $R$.
    Therefore, for every $t \ge T_1$, the index $i_t$ selected by the algorithm belongs to $I$.

    Since the selected index $i_t$ satisfies $i_t + m_{i_t}(t) \le R$, we always have $i_t \le R$.
    There are only finitely many indices in $I \cap \{1, \dots, R\}$ and
    each corresponding generator makes only finitely many mistakes on $K$.
    Thus there is a finite time $T_2$ such that for every $i \in I \cap \{1, \dots, R\}$
    and every $t \ge T_2$, we have
    \[G_i(x_1, \dots, x_t) \in K \setminus S_t.\]

    Let $\tst = \max\{T_1, T_2\}$.
    For every $t \ge \tst$, the selected index $i_t$ lies in $I \cap \{1, \dots, R\}$.
    Therefore
    \[G(x_1, \dots, x_t) = G_{i_t}(x_1, \dots, x_t) \in K \setminus S_t.\]
    Thus $G$ generates correctly in the limit on the neutral enumeration of $K$,
    implying that $\SC$ is neutrally generatable in the limit.
\end{proof}

We now modify the above proof to show that neutral generation without repetition
is also closed under countable union.

\begin{corollary}
    \label{thm:neutral_union_no_repetitions}
    Let $\SC_1$, $\SC_2$, \dots\ be a countable sequence of language collections over the same universe
    $U$ with the same global ordering $u_1 \prec u_2 \prec \dotsb$.
    Suppose that each $\SC_i$ is neutrally generatable in the limit without repetition.
    Then the union
    \[
        \SC = \bigcup_{i = 1}^{\infty} \SC_i
    \]
    is also neutrally generatable in the limit without repetition.
\end{corollary}
\begin{proof}
    For each $i$, choose a generator $G_i$ that succeeds without repetition on $\SC_i$.
    Keep the notation $z_{i,j}$ for its output after the first $j$ examples.
    In the preceding proof, we detect an incorrect output if it was already an observed example when produced,
    or if later examples show that it is absent from the language.
    We now also count an output as incorrect when it equals an earlier output of the same generator:
    $z_{i,j} = z_{i,h}$ for some $h < j$.
    Let $m_i(t)$ count the outputs of $G_i$ that have been identified as incorrect by time $t$.
    Each incorrect output is counted separately, even if several outputs are the same string.
    As before, select the smallest index minimizing $i + m_i(t)$ and use that generator's current output.

    Fix a language $K$ in the union.
    Every incorrect output of $G_i$ is eventually identified, and a correct output is never counted as incorrect.
    Therefore, if $G_i$ makes finitely many incorrect outputs, $m_i(t)$ eventually stops changing.
    If it makes infinitely many incorrect outputs, $m_i(t)$ increases without bound.

    Choose an index $q$ such that $K \in \SC_q$, so $G_q$ makes only finitely many incorrect outputs on $K$.
    Let $R$ be $q$ plus the total number of these incorrect outputs.
    Since $q + m_q(t) \le R$ at every time $t$, the selected index $i$ satisfies $i + m_i(t) \le R$.
    In particular, only indices at most $R$ can be selected.
    Among these finitely many generators, those with infinitely many incorrect outputs eventually have sums above $R$.
    Each remaining generator has only finitely many incorrect outputs, all of which are eventually identified,
    so its sum $i + m_i(t)$ eventually stops changing.
    Because we always prefer the smallest index when sums are equal,
    there is an index $p$ that is selected at every sufficiently large time.
    The generator $G_p$ makes only finitely many incorrect outputs, including repetitions of its earlier outputs.

    Let $B$ be the finite set of outputs made by the combined algorithm before it begins always using $G_p$.
    Every string in $B \cap K$ eventually appears as an example.
    From then on, a correct output of $G_p$ cannot be one of these strings because it has already been observed.
    It also cannot belong to $B \setminus K$, since those strings are outside the language.
    Thus all sufficiently late outputs avoid $B$.
    Every output made by the combined algorithm after it begins always using $G_p$ is also an output of $G_p$.
    Once $G_p$ produces only correct outputs without repetition, its outputs differ from all of these earlier outputs.
    The combined algorithm therefore eventually generates correctly without repeating any previous output.
\end{proof}

We note that the same proof shows that neutral generatability
(both with or without repetition) is closed under finite unions.
We now separate $\AdvR$ and $\NeuNR$.

\begin{theorem}
    \label{thm:neutral_not_adversarial}
    There exists a language collection that is neutrally generatable in the limit without repetition
    but is not adversarially generatable in the limit, even when repetitions are allowed.
\end{theorem}
\begin{proof}
    We know that there exist collections $\SC_1$ and $\SC_2$
    such that $\SC_1$ and $\SC_2$ are both adversarially generatable in the limit without repetition,
    but $\SC_1 \cup \SC_2$ is not generatable with repetition~\cite{HKMV25,BPZ26}.
    Since each $\SC_i$ is adversarially generatable in the limit without repetition,
    they are also both neutrally generatable in the limit without repetition.
    Applying~\Cref{thm:neutral_union_no_repetitions}, the union $\SC_1 \cup \SC_2$ is neutrally generatable
    in the limit without repetition, which gives the desired separation.
\end{proof}

%% file: no_repeat.tex
Finally, we turn to adversarial generation and show that $\AdvNR = \AdvR$.

\begin{theorem}
    \label{thm:adversarial_no_repetition_equivalence}
    A language collection is adversarially generatable in the limit without repetition
    if and only if it is adversarially generatable in the limit with repetition.
\end{theorem}
    Let $\SC$ be a collection that is adversarially generatable in the limit with repetition
    and let $G$ be such an algorithm for $\SC$.
    We will construct an algorithm $H$ that adversarially generates in the limit for $\SC$
    without repetition.
    First, we note that we can assume $G$ never outputs a string already in its input.
    Indeed, whenever $G$ outputs a string in its input,
    replace that output by any string that is absent from the input.
    This changes only outputs that were already incorrect,
    so $G$ still adversarially generates $\SC$ in the limit.

    At a very high level, we construct $H$ by simulating the outputs of $G$ for a given enumeration.
    If $G$ returns a string that it has already output, we need $G$ to return a different string.
    Appending that string to $G$'s input prevents $G$ from returning it again.
    To use this observation, we must ensure that subsequent outputs belong to the language being enumerated.
    The following lemma provides the property we will need.

\begin{lemma}
    \label{lem:adversarial_correct_extensions}
    Suppose $G$ adversarially generates a language collection $\SC$ in the limit with repetition.
    For every $K \in \SC$ and every enumeration $x_1$, $x_2$, \dots\ of $K$,
    there exist a finite ordered list $a$ of distinct strings from $K$ and an integer $m \ge 1$
    such that $G(b) \in K$ for every finite ordered list $b$ satisfying the following conditions:
    \begin{enumerate}
        \item The list $b$ begins with $a$ and has at least one further entry.
        \item The entries of $b$ are distinct strings from $K$.
        \item The list $b$ contains $x_1$, \dots, $x_m$, in any order.
    \end{enumerate}
    Both $a$ and $m$ may depend on the language $K$ and its enumeration.
\end{lemma}
\begin{proof}
    Fix an arbitrary $K \in \SC$ and an enumeration $x_1$, $x_2$, \dots\ of $K$.
    Start with the empty list $a_0$.
    We construct $a$ iteratively, where at each step $d \ge 1$
    we try to extend $a_{d-1}$ to a longer finite ordered list $a_d$
    of distinct strings from $K$ such that $G(a_d) \notin K$.
    We also require $a_d$ to contain $x_1$, \dots, $x_d$.
    We will show that this process stops after finitely many steps
    and set $a$ equal to the last list constructed.

    We now specify which $a_d$ to choose when several extensions satisfy these requirements.
    Fix an enumeration $r_1$, $r_2$, \dots\ of all nonempty finite ordered lists
    of distinct strings from $U$.
    This enumeration of finite ordered lists is fixed independently of $K$ and the
    adversary enumeration of $K$.
    Let $S_n = \{x_1, \dots, x_n\}$ for $n \ge 1$.
    For a finite sequence $s$, write $\ct(s)$ for the set of its entries.
    Write $a \triangleleft b$ when the ordered list $b$ begins with all entries of $a$, in the same order,
    and has at least one further entry.

    Given $a_{d-1}$, choose $a_d$ to be the first $r_i$ in the fixed enumeration satisfying
    \[
        a_{d-1} \triangleleft r_i, \qquad
        S_d \subseteq \ct(r_i) \subseteq K, \qquad G(r_i) \notin K.
    \]
    Stop if no such list exists.

    This construction must stop after finitely many choices.
    Otherwise, the lists $a_1 \triangleleft a_2 \triangleleft \dots$ fit together into one infinite sequence.
    Its entries are distinct and belong to $K$, and every $x_d$ occurs in $a_d$ because $S_d \subseteq \ct(a_d)$.
    It is therefore an enumeration of $K$, possibly different from the original enumeration.
    Since $G(a_d) \notin K$ for every $d$, the algorithm is incorrect at infinitely many prefixes
    of this enumeration, contradicting its guarantee for every enumeration of $K$.

    Let $D \ge 0$ be the number of choices made, and set $a = a_D$ and $m = D + 1$.
    Like the lists $a_1$, \dots, $a_D$, the number $D$ may depend on $K$ and its enumeration.
    If there were no choices, then $a = a_0$ is empty.
    Consider any finite ordered list $b$ of distinct strings from $K$
    that properly extends $a_D$ and contains $S_{D+1}$.
    If $G(b) \notin K$, then $b$ would qualify for another choice at step $D + 1$,
    contradicting that the construction has stopped.
    Therefore $G(b) \in K$.
\end{proof}
We now prove~\Cref{thm:adversarial_no_repetition_equivalence}.
\begin{proof}[Proof of~\Cref{thm:adversarial_no_repetition_equivalence}]
    Fix an arbitrary target language $K \in \SC$
    and an enumeration $x_1$, $x_2$, \dots\ of $K$.
    Since $G$ generates in the limit, it must eventually output
    only unseen strings from $K$, but it may repeat its earlier outputs.
    Let $S_n = \{x_1, \dots, x_n\}$ for $n \ge 1$.
    Use the notation and fixed enumeration $r_1$, $r_2$, \dots\ from the proof
    of~\Cref{lem:adversarial_correct_extensions}.
    Apply the construction in that proof to the adjusted algorithm $G$, the language $K$, and this enumeration.
    Let $a_0$, \dots, $a_D$ be the finite ordered lists chosen there, and set $a = a_D$ and $m = D + 1$.

    We now construct the algorithm $H$.
    We define $H$ recursively on the number of examples.
    To define $H(x_1, \dots, x_n)$ for $n \ge 1$, assume that its values
    on all shorter nonempty input sequences have already been defined.
    Let $B_n = \{H(x_1, \dots, x_j) : 1 \le j \le n-1\}$ be the set of its earlier outputs.
    In the proof of~\Cref{lem:adversarial_correct_extensions}, we chose the lists $a_1$, \dots, $a_D$
    of distinct strings from $K$ such that $G(a_i) \notin K$ for every $i \in [D]$.
    At round $n$, $H$ instead searches among $r_1$, \dots, $r_n$ for lists $r_i$
    whose entries belong to $S_n$ and for which $G(r_i) \notin S_n$.
    These conditions can be checked from the observed examples and evaluations of $G$.
    Start this search with an empty ordered list $p$ and set $d = 1$.
    Here $d$ is the index of the next selection within round $n$;
    the round $n$ and the observed set $S_n$ remain fixed throughout this search.

    To make the $d$th selection, examine $r_1$, \dots, $r_n$ in increasing order of their indices.
    A candidate $r_i$ must begin with $p$ and have at least one further entry.
    It must contain $x_1$, \dots, $x_d$, use only observed examples,
    and leave at least one observed example unused.
    For each candidate satisfying these requirements, evaluate $G(r_i)$
    and check whether its output has appeared among the observed examples.
    Select the first candidate whose output has not appeared.
    Thus $H$ selects the first $r_i$ among $r_1$, \dots, $r_n$ satisfying
    \begin{equation}
        \label{eq:no_repeat_candidate}
        p \triangleleft r_i, \qquad
        S_d \subseteq \ct(r_i) \subsetneq S_n, \qquad G(r_i) \notin S_n.
    \end{equation}
    If such an $r_i$ is found, replace $p$ by $r_i$, increase $d$ by $1$,
    and examine $r_1$, \dots, $r_n$ again from the beginning, using the updated $p$ and $d$.
    If none of $r_1$, \dots, $r_n$ satisfies these conditions, stop and keep the current $p$.

    Every selection increases the length of $p$ by at least one.
    Its entries are distinct observed examples, and at least one observed example remains unused,
    so its length is at most $n - 1$.
    Thus the search stops after at most $n - 1$ selections and never requires $S_d$ with $d > n$.
    Each attempt to make a selection examines at most $n$ finite ordered lists.

    When the search stops, form a new ordered list by copying $p$
    and then appending all observed examples absent from $p$, in the order in which they were observed.
    Denote this new ordering of $x_1$, \dots, $x_n$ by $q = (q_1, \dots, q_n)$.
    At least one example is appended, so $p \triangleleft q$, even when the search makes no selection.
    This reordering is used only for calls to $G$ while computing $H(x_1, \dots, x_n)$;
    the earlier outputs of $H$, and hence $B_n$, remain unchanged.

    To obtain its output, $H$ first evaluates $G$ on a copy of $q$.
    If $G$'s output belongs to $B_n$, append it to the list just supplied to $G$
    and evaluate $G$ on the enlarged list.
    Continue in this way, retaining every appended string, until an output lies outside $B_n$,
    and define $H(x_1, \dots, x_n)$ to be that output.
    During these calls, starting with $G(q)$, every input list contains all observed examples
    and every string appended after an earlier call in this sequence.
    Since $G$ never returns a string already in its input, the outputs of these calls
    are distinct and lie outside $S_n$.
    Since $B_n$ contains at most $n - 1$ strings, at most $n$ calls are needed
    to obtain an output outside $S_n \cup B_n$.
    When $n = 1$, the search makes no selection and $B_1$ is empty, so $H(x_1) = G(x_1)$.
    This completes the definition of $H$.
    Every step uses only the fixed list, the observed examples, earlier outputs of $H$, and evaluations of $G$.
    Thus the same algorithm is defined for every language and enumeration.

    We now prove that $H$ generates correctly without repetition after sufficiently many examples.
    We first show that, on every sufficiently late round, its first $D$ selections
    exist and equal the finite ordered lists $a_1$, \dots, $a_D$ constructed using $K$.
    The round after which this holds may depend on $K$ and its enumeration.
    This will ensure that $q$ properly extends $a_D$, even if the search makes additional selections.
    For $D \ge 1$, we prove by induction on $d \in [D]$ that, on every sufficiently late round,
    the first $d$ selections exist and equal $a_1$, \dots, $a_d$.
    Suppose the first $d - 1$ selections agree with $a_1$, \dots, $a_{d-1}$ on every sufficiently late round.
    When $d = 1$, the current list is $p = a_0$, so there are no earlier selections to consider.
    When searching for the $d$th selection on these rounds, the current list is $p = a_{d-1}$.

    We first check that $a_d$ eventually satisfies all the conditions for this selection.
    The list $a_d$ occurs at a fixed position in the enumeration $r_1$, $r_2$, \dots,
    so eventually it is among $r_1$, \dots, $r_n$.
    Its finitely many entries belong to $K$, so they all eventually appear as examples.
    Since $K$ is infinite and $a_d$ is finite, a string of $K$ absent from $a_d$ eventually appears as well.
    Hence $\ct(a_d) \subsetneq S_n$ on every sufficiently late round.
    Also, $G(a_d) \notin K$, so $G(a_d) \notin S_n$ on every round.
    Together with $a_{d-1} \triangleleft a_d$ and $S_d \subseteq \ct(a_d)$,
    these facts show that $a_d$ eventually satisfies~\Cref{eq:no_repeat_candidate} on every subsequent round.

    We next check that every $r_i$ preceding $a_d$ in the fixed enumeration
    eventually fails a condition for the $d$th selection.
    Such an $r_i$ cannot be selected if it does not properly extend $a_{d-1}$ or does not contain $S_d$.
    Every preceding $r_i$ that satisfies those two requirements must either contain a string outside $K$
    or satisfy $G(r_i) \in K$.
    Otherwise, the construction in the proof of~\Cref{lem:adversarial_correct_extensions}
    would have selected $r_i$ instead of $a_d$.
    In the first case, its entries can never all belong to $S_n$.
    In the second case, $G(r_i)$ eventually appears as an example,
    after which $G(r_i) \notin S_n$ is false on every round.
    Only finitely many inputs precede $a_d$ in the list.
    Therefore, on every sufficiently late round, all these inputs fail a condition and $a_d$ qualifies.
    The search then selects $a_d$, completing the induction.

    Consequently, after sufficiently many examples, the first $D$ selections always equal
    $a_1$, \dots, $a_D$.
    Any additional selections properly extend the preceding input, and $q$ properly extends the last selection.
    Thus $a_D \triangleleft q$ on every such round.
    If $D = 0$, this conclusion holds on every round because $a_D$ is empty and $q$ is nonempty.
    The algorithm does not need to know $D$ or recognize when its selections agree with these inputs.

    Now take any sufficiently large round $n$ so that $a_D \triangleleft q$ and $n \ge D + 1 = m$.
    The input $q$ contains all observed examples and consists of distinct strings from $K$,
    so~\Cref{lem:adversarial_correct_extensions} gives $G(q) \in K$.
    If this output belongs to $B_n$, the algorithm appends it before calling $G$ again.
    The appended string belongs to $K$ and is absent from the current input.
    The enlarged input still properly extends $a_D$, contains $S_m$, and consists of distinct strings from $K$.
    Thus~\Cref{lem:adversarial_correct_extensions} also guarantees that the next output belongs to $K$.
    Repeating this argument shows that every call in this sequence, starting with $G(q)$,
    returns a member of $K$.
    The final output also lies outside $S_n \cup B_n$, as proved in the definition of $H$.
    Therefore $H$ generates correctly without repetition on this round and every subsequent round.
    Since $K \in \SC$ and its enumeration were arbitrary, $H$ adversarially generates $\SC$ in the limit
    without repetition.
\end{proof}

%% file: active_hierarchy.tex
We first prove \cref{item:active_hierarchy} of \Cref{thm:active_main}.

\begin{theorem}
    \label{thm:active_no_repeat_hierarchy}
    For every $k \ge 2$, there exists a language collection $\SC_k$ that is actively $k$-generatable
    without repetition but is not actively $(k - 1)$-generatable with repetition.
\end{theorem}
\begin{proof}
    Fix $k \ge 2$.
    Each string in our construction is a set of $k$ distinct positive integers,
    so the universe is $U_k = \binom{\NN}{k}$.
    We define $\SC_k$ by specifying a method for choosing an infinite enumeration $x_1$, $x_2$, \dots.
    Each allowed enumeration gives a language $L = \{x_1, x_2, \dots\}$,
    and $\SC_k$ consists of all languages obtained in this fashion.
    We construct each enumeration in blocks of $k$ examples.

    Write the blocks as $I_n = (x_{nk+1}, \dots, x_{(n+1)k})$ for $n \ge 0$.
    Each block will consist of $k$ pairwise disjoint strings.
    Consider an arbitrary block $I_n$ and let its strings be $(A_1, \dots, A_k)$,
    where we write each set increasingly as $A_i = \{a_{i,1} < \dots < a_{i,k}\}$.
    Regard these lists as the rows of a $k \times k$ array and take its columns:
    \[
        \operatorname{col}_j(A_1, \dots, A_k) = \{a_{1,j}, \dots, a_{k,j}\}
        \qquad (j \in [k]).
    \]
    The columns are pairwise disjoint, and each column shares exactly one integer with each row.
    In particular, no column equals a row because $k \ge 2$.

    Start with any $k$ pairwise disjoint strings as $I_0$, and name their columns $T_1$, \dots, $T_k$.
    We number all later columns consecutively in the same way.
    Suppose that $I_0$, \dots, $I_{n-1}$ have been constructed for some $n \ge 1$.
    Their columns are $T_1$, \dots, $T_{nk}$, so $T_n$ has already been defined.
    Let the first example in $I_n$ be $T_n$.
    For its remaining $k - 1$ examples, choose pairwise disjoint $k$-element sets
    using only integers that have not appeared in any earlier block.
    These sets are also disjoint from $T_n$, whose integers all come from earlier blocks.
    Name the columns of $I_n$ by $T_{nk+j} = \operatorname{col}_j(I_n)$ for $j \in [k]$.
    Continue this construction indefinitely.
    Note that every column $T_j$ is eventually presented as an example, namely the first example of $I_j$.

    Let $L = \{x_1, x_2, \dots\}$ be the set of strings in the resulting enumeration.
    Define $\SC_k$ to consist of all such languages $L$, over every choice permitted by the construction.

    We now verify two properties needed for the upper and lower bounds.
    First note that all columns $T_1$, $T_2$, \dots\ are distinct,
    and each $T_j$ appears as an example exactly once, as the first row of $I_j$.
    This follows because columns in the same block are disjoint,
    and each later column contains previously unused integers.

    Next, we claim that every language $L \in \SC_k$ satisfies
    \begin{equation}
        \label{eq:no_repeat_linear}
        \abs{A \cap B} \le 1 \qquad \text{for any distinct strings $A$, $B \in L$.}
    \end{equation}
    We prove this by induction, considering all rows and columns of the blocks constructed so far.
    The rows of $I_0$ are pairwise disjoint, as are its columns,
    and each row and column share exactly one integer.
    Thus the intersection bound holds after constructing $I_0$.

    A later block $I_n$ has $T_n$ as its first row
    and the next $k - 1$ rows containing only previously unused integers.
    The latter rows are disjoint from all earlier strings and from one another.
    Each new column contains one integer from $T_n$ and $k - 1$ previously unused integers.
    It can therefore share at most its single integer from $T_n$ with any string from an earlier block.
    Within $I_n$, the columns are pairwise disjoint and each column shares one integer with each row.
    This proves the induction step.

    We now show that $\SC_k$ can be actively $k$-generated without repetition.
    We define $G_k$ to output the columns $T_1$, $T_2$, \dots\ in order, beginning at time $k$.
    Specifically, for each $n \ge 0$ and $j \in [k]$, it outputs $\operatorname{col}_j(I_n)$ at time $(n + 1)k + j - 1$.
    The block $I_n$ is complete at time $(n + 1)k$, so the generator can compute all these columns
    from examples it has already received.
    These output times cover every round from time $k$ onward.
    At each earlier time $1 \le t < k$, let $G_k$ simply output the previous adversary example $x_t$.

    To verify correctness, fix $L \in \SC_k$ and present
    the strings of $L$ in the enumeration that was used to construct $L$.
    Recall that the strings in each block $I_n$ of this enumeration are the rows of a $k \times k$ array,
    whose columns are $T_{nk+1}$, \dots, $T_{(n+1)k}$.
    For every $j \ge 1$, the algorithm outputs $T_j$ at time $j + k - 1$,
    and the string $T_j$ later appears in the enumeration at time $jk + 1 > j + k-1$.
    Furthermore, the columns are distinct from one another and from the initial rows output before time $k$.
    Thus $G_k$ actively $k$-generates $\SC_k$ without repetition.

    It remains to prove that $\SC_k$ is not actively $(k - 1)$-generatable with repetition.
    Let $r = k - 1$, and fix an arbitrary generator $H \colon U_k^\star \to U_k$.
    We will choose a language $L \in \SC_k$ for which $H$ is incorrect
    after every ordered sequence of $r$ distinct examples from $L$.
    We first prove the following consequence of~\Cref{lem:finite_free_set}:
    there exists an infinite set $M \subseteq \NN$ such that
    \begin{equation}
        \label{eq:no_repeat_atom_free}
        H(A_1, \dots, A_r) \cap M \subseteq A_1 \cup \dots \cup A_r
    \end{equation}
    for every ordered tuple of distinct $k$-element subsets $A_1$, \dots, $A_r$ of $M$.
    In words, any integer in the output that belongs to $M$ must already occur in one of the inputs.

    We begin proving~\Cref{eq:no_repeat_atom_free}
    by constructing the functions needed to apply~\Cref{lem:finite_free_set}.
    We start by recording how the input sets $A_1$, \dots, $A_r$ overlap.
    Together, these sets contain some number $m \le rk$ of distinct integers.
    List the integers in $A_1 \cup \dots \cup A_r$ in increasing order as $u_1 < \dots < u_m$.
    For each $i \in [r]$, define
    \[
        J_i = \{j \in [m] : u_j \in A_i\}.
    \]
    Thus $J_i$ records which positions in this list contain integers belonging to $A_i$.
    This gives an ordered tuple $\tau = (J_1, \dots, J_r)$ of distinct $k$-element subsets of $[m]$
    with $J_1 \cup \dots \cup J_r = [m]$.
    There are only finitely many such tuples because $m \le rk$.

    For each such $\tau$, we define $k$ functions $f_{\tau,1}$, \dots, $f_{\tau,k}$.
    Given distinct positive integers $z_1$, \dots, $z_m$, run $H$ on the corresponding input sets
    and list the $k$ integers in its output in increasing order:
    \[
        H(\{z_j : j \in J_1\}, \dots, \{z_j : j \in J_r\}) = \{b_1 < \dots < b_k\}.
    \]
    Define $f_{\tau,\ell}(z_1, \dots, z_m) = b_\ell$ for each $\ell \in [k]$.
    Apply~\Cref{lem:finite_free_set} with $X = \NN$ to this finite family of functions.
    It gives an infinite set $M$ such that, on any tuple of distinct integers from $M$,
    each $f_{\tau,\ell}$ returns either one of its input integers or an integer outside $M$.
    Every ordered tuple of distinct $k$-element subsets of $M$ has one of the descriptions above.
    Applying this conclusion to all $k$ integers in its output proves~\Cref{eq:no_repeat_atom_free}.

    Now construct a language $L \in \SC_k$ using only integers from $M$.
    This is possible because each block requires only finitely many previously unused integers and $M$ is infinite.
    Consider any ordered tuple of distinct strings $A_1$, \dots, $A_r$ from $L$.
    Suppose that $B = H(A_1, \dots, A_r)$ is a correct output, so $B \in L \setminus \{A_1, \dots, A_r\}$.
    Every integer in $B$ belongs to $M$, so~\Cref{eq:no_repeat_atom_free} gives
    $B \subseteq A_1 \cup \dots \cup A_r$.
    On the other hand, $B$ shares at most one integer with each input by~\Cref{eq:no_repeat_linear}.
    The set $B$ has size $k$, but there are only $k-1$ previous inputs, which is a contradiction.
    Thus, $H$ is incorrect at time $k - 1$ under every enumeration of $L$.
    Since $H$ was arbitrary, $\SC_k$ is not actively $(k - 1)$-generatable with repetition.
\end{proof}

%% file: active_unbounded.tex
We now prove \cref{item:active_uniform} of \Cref{thm:active_main}.

\begin{theorem}
    \label{thm:active_no_uniform_bound_without_repetitions}
    There exists a language collection that is actively generatable in the limit without repetition
    but is not actively $k$-generatable for any finite $k$, even when output repetitions are allowed.
\end{theorem}
\begin{proof}
    For each $m \ge 2$, let $\SC_m$ over $U_m$ be the collection from~\Cref{thm:active_no_repeat_hierarchy},
    and let $G_m$ actively $m$-generate $\SC_m$ without repetition.
    Replace each string $x \in U_m$ by the ordered pair $(m, x)$.
    The first coordinate records which of the collections the string comes from.
    The resulting universe $U = \bigcup_{m \ge 2} (\{m\} \times U_m)$ is countable.
    Define
    \[
        \SC = \bigcup_{m \ge 2} \{\{m\} \times L : L \in \SC_m\}.
    \]
    On a target language $\{m\} \times L$, every example has first coordinate $m$.
    Thus the first example tells the algorithm to use $G_m$.
    On examples $(m, x_1)$, \dots, $(m, x_t)$, the algorithm outputs $(m, G_m(x_1, \dots, x_t))$.
    If an input sequence contains different first coordinates, let the output be arbitrary;
    no language in $\SC$ can produce such a sequence.
    To see that $\SC$ is actively generatable in the limit without repetition,
    consider an arbitrary target language $\{m\} \times L$.
    Choose an enumeration of $L$ on which $G_m$ generates correctly without repetition from time $m$ onward.
    Presenting the corresponding ordered pairs gives an enumeration of $\{m\} \times L$.
    From time $m$ onward, each output pair belongs to this language
    and differs from all earlier example pairs and output pairs.
    Thus $\SC$ is actively generatable in the limit without repetition.

    We now show that $\SC$ is not actively $k$-generatable with repetition for any finite $k$.
    Suppose that an algorithm $H$ actively $k$-generates $\SC$ with repetition for some finite $k$,
    and set $m = k + 1$.
    We use $H$ to construct an algorithm for $\SC_m$ that succeeds after $k$ examples.
    On examples $x_1$, \dots, $x_t$ from $U_m$, run $H$ on $(m, x_1)$, \dots, $(m, x_t)$.
    If $H$ outputs a pair $(m, z)$, output $z$.
    If its output has a different first coordinate, output a fixed element of $U_m$.
    For each $L \in \SC_m$, there is an enumeration of $\{m\} \times L$
    on which $H$ generates correctly from time $k$ onward.
    Removing the first coordinate from each example gives an enumeration of $L$.
    Every correct output of $H$ at time $t$ has the form $(m, z)$ with $z \in L \setminus \{x_1, \dots, x_t\}$.
    Thus the constructed algorithm generates correctly from time $k$ onward on this enumeration of $L$.
    It therefore actively $k$-generates $\SC_m$,
    contradicting~\Cref{thm:active_no_repeat_hierarchy} because $k = m - 1$.
\end{proof}

%% file: neutral_generation.tex
In this section, we establish~\Cref{thm:neutral_intro_hierarchy}.

\subsection{Finite Levels of the Hierarchy}\label{sec:neutral_hierarchy}

We first prove \cref{item:neutral_hierarchy} of \Cref{thm:neutral_intro_hierarchy}.

\begin{theorem}
    \label{thm:neutral_hierarchy}
    For every $k \ge 2$, there is a collection that is neutrally $k$-generatable without repetition
    but is not neutrally $(k - 1)$-generatable with repetition.
\end{theorem}
\begin{proof}
    Fix an arbitrary $k \ge 2$ and let
    \begin{align*}
        L_0 &= \{1, 2, \dots, k - 1\} \cup \{k, k+2, k+4, \dots\}, \\
        L_1 &= \{1, 2, \dots, k - 1\} \cup \{k+1, k+3, k+5, \dots\}.
    \end{align*}
    We set the collection to be $\SC = \{L_0, L_1\}$.
    We first show that $\SC$ is neutrally $k$-generatable without repetition.
    The $k$-th string in a neutral enumeration of $L_0$ is $k$,
    while the $k$-th string in a neutral enumeration of $L_1$ is $k+1$.
    Thus, after seeing $k$ strings, the algorithm can determine
    whether the target language is $L_0$ or $L_1$,
    allowing the algorithm to correctly generate without repetition at all time-steps at least $k$.

    To see that $\SC$ is not neutrally $(k-1)$-generatable with repetition,
    assume for contradiction that there is an algorithm $G$ that neutrally $(k-1)$-generates for $\SC$.
    Note that the first $k-1$ strings in a neutral enumeration of both $L_0$ and $L_1$
    are exactly $1$, $2$, \dots, $k-1$.
    Thus, the algorithm's output $z_{k-1}$ at time $k-1$ must be an integer larger than $k - 1$.
    For any $z_{k-1} > k - 1$, we see that either $L_0$ or $L_1$ does not contain $z_{k-1}$.
    This implies that there is a target language $K \in \SC$ where the algorithm's output $z_{k-1}$
    at time $k-1$ is not contained in $K$.
    Thus, the algorithm does not neutrally $(k-1)$-generate with repetition.
\end{proof}

\subsection{Neutral Uniform Generation}\label{sec:neutral_uniform}

We next prove \cref{item:neutral_uniform} of \Cref{thm:neutral_intro_hierarchy}.

\begin{theorem}
    There exists a countable collection that is adversarially, and hence neutrally,
    generatable in the limit without repetition,
    but is not neutrally $k$-generatable for any finite $k$, even when repetitions are allowed.
    \label{thm:neutral_unif_ungen}
\end{theorem}
\begin{proof}
    Consider the collection $\SC = \{L_i \mid i \in \NN\}$,
    where each $L_i = \NN \setminus \{i\}$ is the language containing all positive integers except $i$.
    This collection is countable, so it is adversarially generatable in the limit~\cite{KM24}.

    We now show that $\SC$ is not neutrally $k$-generatable with repetition for any finite $k$.
    Assume for contradiction that there is some integer $k$
    and an algorithm $G$ that neutrally $k$-generates with repetition for $\SC$.
    Let $z$ be the algorithm's output when given the input sequence $1$, \dots, $k$.
    Since this input sequence is the beginning of a neutral enumeration of $L_{k+1}$,
    the output $z$ must be an unseen integer from $L_{k+1} \setminus \{1, \dots, k\}$.
    Thus, $z$ is an integer larger than $k+1$.

    Now consider the language $L_z$.
    Since $z > k+1$, the initial sequence $1$, \dots, $k$
    is exactly the first $k$ elements of a neutral enumeration of $L_z$.
    By definition, the algorithm's output on this input sequence is $z$, which is not contained in $L_z$.
    Thus, the algorithm does not neutrally $k$-generate for $\SC$.
\end{proof}

%% file: closing.tex
In this paper, we initiated the study of language generation in the limit in non-adversarial environments. We obtained an inclusion hierarchy for active, neutral, and adversarial generation, also capturing the role of output repetition in each model. We also introduced a notion of complexity defined by the number of example strings required before a generator can start generating strings correctly from the target language, and obtained strict hierarchies for active and neutral generation with this complexity measure. 

We see both these directions, exploring different environments for language generation and understanding measures of complexity of language generation, as conceptually important for future research. In the former direction, our work can be broadly viewed as a ``beyond worst-case'' approach to the study of language generation. An alternative natural approach to this question is to empower the learner with membership queries which enable it to overcome worst-case barriers. An interesting direction is to compare this model with active generation and more generally, to understand the relative value of different forms of interaction between the generator and the environment. In the latter direction, there have been various recent attempts at providing a complexity-theoretic structure to language generation, based on memory/space usage of the generator, the formal complexity of the language collections, and others. Again, comparing these measures with the measure we introduced in this paper, that of the number of example strings required for correct generation, is an interesting direction of future research.

%% file: related.tex
There have been many recent works studying the KM language generation model.
One line of research has focused on formalizing the tradeoff
between correctness and breadth of generation.
Various notions of breadth have been formalized, which study the ``fraction'' of strings
in the target language that the algorithm eventually
generates~\cite{CP25,KMV25,KW25,KW26,MVYZ26,KMV26,KW27,GMDT26,LHSGJG26,CLSWZ27}.
Another line of work has studied the impact of noise or omissions,
where the adversary is allowed to either add or remove strings
from its enumeration of the target language~\cite{RR25,MVYZ26,BPZ26,LZ26,KW26,HP26}.
Other work has investigated whether generatability is closed under finite unions~\cite{HKMV25,BPZ26}.

Another line of research has investigated notions of uniform and non-uniform generation,
which enforce additional constraints on the (finite) time at which the
algorithm must generate correctly, or the number of mistakes the algorithm can
make~\cite{LRT25,CP25,CP26,ABCK26,KPR26,JKO26,BPZ26}.
There has also been a wide range of work studying natural variants of language generation,
or settings that impose additional constraints on the adversary or
algorithm~\cite{PRR25,AAK26,LRT26,RVS26,MVYZ26a,LHJG26,PF25,LHJG26a,FPPSS26,PWZ27}.
Finally, there has been work that revisits the problem of language
identification~\cite{PSV26,CPT26,CKP26,CKP27}.

%% file: active_hierarchy_original.tex
In this section, we prove two theorems that combine to form a weaker version of~\Cref{thm:active_main}.

\begin{theorem}
    \label{thm:unif_sep}
    For any $k \ge 2$, there exists a collection $\SC_k$ that is actively $k$-generatable with repetition,
    but not actively $(k-1)$-generatable with repetition.
\end{theorem}

The above theorem corresponds to the first part of~\Cref{thm:active_main},
but the algorithm only $k$-generates for $\SC_k$ with repetition.
We also show an analogue for the second part of~\Cref{thm:active_main}.

\begin{theorem}
    \label{thm:unif_nexist}
    There exists a collection that is not actively uniformly generatable with repetition.
\end{theorem}

The second part of~\Cref{thm:active_main} states that there exists a collection
that is actively generatable in the limit without repetition,
but is not actively uniformly generatable with repetition.
Since all collections are actively generatable in the limit with repetition (\Cref{thm:active_limit}),
our above~\Cref{thm:unif_nexist} shows that there exists a collection that is actively generatable in the limit
with repetition, but not actively uniformly generatable with repetition.

The results in this section were obtained entirely by the human authors without AI assistance.
We include these versions of the proofs because they contain different ideas that may
be useful for future study in active language generation.

We state the infinite hypergraph Ramsey theorem, which will be used in our proof of \Cref{thm:unif_nexist}.

\begin{theorem}[Theorem A in~\cite{Ram30}]
    \label{thm:ramsey-hypergraph}
    Let $U$ be an infinite universe, and color each size $n$ subset of $U$ one of $c$ colors (where $c$ is finite).
    There exists an infinite subset $S \subseteq U$ such that every size $n$ subset of $S$ has the same color.
\end{theorem}

We now prove~\Cref{thm:unif_nexist}.

\begin{proof}[Proof of~\Cref{thm:unif_nexist}]
    Let $\SC = \{L \subseteq \NN \mid \abs{L} = \infty\}$.
    We show that $\SC$ is not actively $k$-generatable for any $k \in \NN$.
    Fix $k \in \NN$ and an arbitrary algorithm $G \colon \NN^k \to \NN$.
    It suffices to construct a language $L \in \SC$ such that for every ordered sequence
    $x_1$, $x_2$, \dots, $x_k$ of distinct elements from $L$, we have
    \[G(x_1, \dots, x_k) \notin L \setminus \{x_1, \dots, x_k\}.\]

    We color the size $k+1$ subsets of $\NN$ with two colors.
    We color a size $k+1$ subset $A \subseteq \NN$ red if there exists an ordered sequence
    $x_1$, $x_2$, \dots, $x_k$ of distinct elements of $A$ such that
    $G(x_1, \dots, x_k) \in A \setminus \{x_1, \dots, x_k\}$.
    Otherwise, we color $A$ blue.

    By \Cref{thm:ramsey-hypergraph}, there exists an infinite subset $L \subseteq \NN$
    such that all size $k+1$ subsets of $L$ have the same color.
    We claim that this color must be blue.
    Assume for contradiction that every size $k+1$ subset of $L$ is red.
    Fix a large $n \gg k$ and let $B \subseteq L$ be a finite subset of size $n$.
    The number of size $k+1$ subsets of $B$ is $\binom{n}{k+1}$.

    We now upper bound the number of red size $k+1$ subsets of $B$.
    For an ordered tuple $x_1$, \dots, $x_k$ of distinct elements of $B$,
    write $X = \{x_1, \dots, x_k\}$.
    We say that this tuple witnesses a size $k+1$ subset $A \subseteq B$ if
    $X \subseteq A$ and $G(x_1, \dots, x_k) \in A \setminus X$.
    Since $\lvert A \rvert = k+1$ and $\lvert X \rvert = k$, this condition forces
    \[A = X \cup \{G(x_1, \dots, x_k)\}.\]
    Thus a fixed ordered tuple can witness at most one size $k+1$ subset of $B$.
    If $G(x_1, \dots, x_k) \in X$, or if $G(x_1, \dots, x_k) \notin B$, then it witnesses no such subset.

    Now choose one witnessing ordered tuple for each red size $k+1$ subset of $B$.
    The preceding paragraph shows that no ordered tuple is chosen for two different subsets.
    Therefore, the number of red size $k+1$ subsets of $B$ is at most the number of ordered tuples
    of $k$ distinct elements of $B$, namely $k! \binom{n}{k}$.

    For sufficiently large $n$, we have $\binom{n}{k+1} > k!\binom{n}{k}$,
    which implies that not all size $k+1$ subsets of $B$ are red.
    This is a contradiction, so all size $k+1$ subsets of $L$ must be blue.

    Now take any ordered tuple $x_1$, $x_2$, \dots, $x_k$ of distinct elements of $L$.
    If $G(x_1, \dots, x_k) \in L \setminus \{x_1, \dots, x_k\}$, then $\{x_1, \dots, x_k, G(x_1, \dots, x_k)\}$
    is a red size $k+1$ subset of $L$, contradicting that all such subsets are blue.
    Thus $G(x_1, \dots, x_k) \notin L \setminus \{x_1, \dots, x_k\}$
    for every ordered tuple of distinct elements of $L$.
    This implies that $G$ does not actively $k$-generate,
    so $\SC$ is not actively uniformly generatable.
\end{proof}

We now begin proving~\Cref{thm:unif_sep}.
First, we note that active $k$-generatability is equivalent to generating a single string correctly at time $k$.
The proof follows closely the proof of \Cref{thm:active_limit} and is deferred to \Cref{sec:omitted}.

\begin{lemma}
    \label{lem:unif_gen_first}
    If there exists an algorithm $G \colon U^{k} \to U$ such that for each $L \in \SC$,
    there exists a partial enumeration $x_1$, $x_2$, \dots, $x_k$ of $L$
    where $G(x_1, x_2, \dots, x_{k}) \in L \setminus \{x_1, x_2, \dots, x_{k}\}$,
    then there exists an algorithm that actively $k$-generates for $\SC$.
\end{lemma}

We now proceed with the proof of the main hierarchy theorem.
The universe for each collection $\SC_k$ is $\NN$.
For each $k \ge 2$, let
\[\SC_k = \{L \subseteq \NN \mid \abs{L} = \infty \text{ and there exist distinct } y_1, \dots, y_k, y_{k+1} \in L
\text{ such that } \sum_{i=1}^{k} y_i = y_{k+1}\}.\]

The easy direction is to show that the collection $\SC_k$ is actively $k$-generatable.
This is because the adversary can use the strings $y_1$, \dots, $y_k$ to signal the algorithm to output $y_{k+1}$.
This is sufficient for active $k$-generation by \Cref{lem:unif_gen_first}.

\begin{lemma}
    \label{lem:unif_pos}
    For any $k \ge 2$, the collection $\SC_k$ is actively $k$-generatable.
\end{lemma}
\begin{proof}
    Fix an arbitrary $k \ge 2$.
    By~\Cref{lem:unif_gen_first}, it suffices to give an algorithm $G \colon \NN^{k} \to \NN$
    that generates correctly exactly at time $k$.
    Consider the algorithm $G$ given by $G(x_1, \dots, x_k) = \sum_{i=1}^{k} x_i$.
    Let $K \in \SC_k$ be an arbitrary target language.
    There must exist distinct strings $y_1$, \dots, $y_k$, $y_{k+1} \in K$
    such that $\sum_{i=1}^{k} y_i = y_{k+1}$.
    For each time $t \in [k]$, set the adversary's output to be $x_t = y_t$.
    At time $k$, the algorithm will output $\sum_{t=1}^{k} x_t = y_{k+1}$,
    which is an unseen string from $K$ as desired.
\end{proof}

The hard direction of \Cref{thm:unif_sep} is to show that the collection $\SC_k$ is not actively $(k-1)$-generatable.
This is stated in the next lemma, and the proof follows over the next few pages.

\begin{lemma}
    \label{lem:unif_not_pos}
    For any $k \ge 2$, the collection $\SC_k$ is not actively $(k-1)$-generatable.
\end{lemma}

Let $r = k-1$ and assume for contradiction that there exists an algorithm $G \colon \NN^{r} \to \NN$
that actively $r$-generates the collection $\SC_k$.
It suffices to assume that $G$ always outputs an element that is not contained in its input.
We will construct a language $L \in \SC_{k}$
such that $G(x) \notin L$ for any input $x \in \NN^{r}$ that is fully contained in $L$.
We call this the {\em anti-closure} property.
We note that the adversary is not allowed to repeat strings in its enumeration,
but our proof will show that $\SC_k$ is not actively $(k-1)$-generatable
even if the adversary can repeat strings in its enumeration.

To ensure that $L \in \SC_k$, it is enough to plant inside it one finite configuration
$Q = \{q_1,\dots,q_k,q_{k+1}\}$ satisfying $\sum_{i=1}^k q_i = q_{k+1}$.
After this seed set $Q$ is chosen, we will extend it to an infinite language $L = Q \cup T$.
The difficulty is in choosing the infinite tail $T$ while satisfying the anti-closure property.
We will achieve this by maintaining a finite forbidden set $F$ while constructing $T$.
The idea is to construct $T$ iteratively, where in each step, we add a new element to $T$ that is not forbidden,
and then enlarge $F$ to prevent future violations of the anti-closure property.

\paragraph{Templates.}
To implement the above plan, we first introduce a way to encode all possible input tuples to $G$.
Fix a large integer $N$, to be chosen later.
Eventually, the seed set $Q$ will lie inside $[N]$,
while the infinite tail $T$ will be chosen from $R = \NN \setminus [N]$.

The inputs to $G$ are ordered $r$-tuples, but Ramsey theory is most naturally applied to unordered subsets.
To connect these two viewpoints, we use \emph{templates}.

A template $\pi$ is an $r$-tuple whose entries are of two possible kinds:
fixed constants from $[N]$ and variables $y_1, y_2, \dots$.
Variables may repeat in a template.
If the template uses exactly $s=s(\pi)$ distinct variables, then we label them as $y_1,\dots,y_s$.

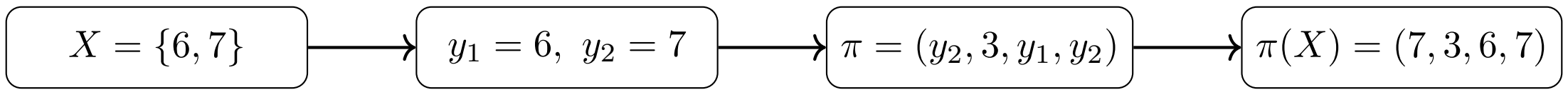
\begin{figure}[t]
    \centering
    \begin{tikzpicture}[
        font=\small,
        box/.style={draw, rounded corners, minimum width=2.8cm, minimum height=.75cm, align=center},
        node distance=1cm
    ]
        \node[box] (set) {$X=\{6,7\}$};
        \node[box, right=of set] (sort) {$y_1=6,\ y_2=7$};
        \node[box, right=of sort] (template) {$\pi=(y_2,3,y_1,y_2)$};
        \node[box, right=of template] (tuple) {$\pi(X)=(7,3,6,7)$};

        \draw[->, thick] (set) -- (sort);
        \draw[->, thick] (sort) -- (template);
        \draw[->, thick] (template) -- (tuple);
    \end{tikzpicture}
    \caption{A template converts an unordered set $X$ of fresh elements into an ordered input tuple for $G$.}
    \label{fig:template_evaluation}
\end{figure}

Given a set \[X=\{a_1< a_2<\cdots<a_s\}\in \binom{R}{s},\]
we evaluate $\pi(X)$ by substituting $y_i = a_i$ for each $i \in [s]$.
For example (see \Cref{fig:template_evaluation}), if $\pi=(y_2, 3, y_1, y_2)$ and $X=\{6, 7\}$,
then the ordered assignment is $y_1 = 6, y_2 = 7$, so $\pi(X) = (7, 3, 6, 7)$.
Note that the same evaluation would be obtained if the set were written as $\{7, 6\}$,
since we always sort the elements increasingly before assigning them to the variables.

\begin{figure}[t]
    \centering
    \begin{tikzpicture}[
        font=\small,
        box/.style={draw, rounded corners, minimum width=2.8cm, minimum height=.75cm, align=center},
        node distance=1cm
    ]
        \node[box] (X) {set $X$};
        \node[box, right=of X] (piX) {tuple $\pi(X)$};
        \node[box, right=of piX] (G) {$G(\pi(X))$};
        \node[box, right=of G] (chi) {$\chi_\pi(X)$};

        \draw[->, thick] (X) -- (piX);
        \draw[->, thick] (piX) -- (G);
        \draw[->, thick] (G) -- (chi);
    \end{tikzpicture}
    \caption{For each template $\pi$, the generator $G$ induces a coloring $\chi_\pi$.}
    \label{fig:template_coloring}
\end{figure}
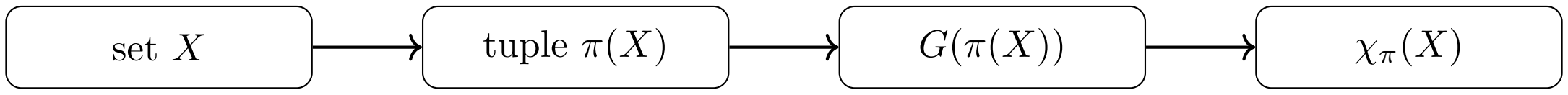

Let $\Pi$ be the set of all such templates.
There are only finitely many templates in $\Pi$: the length $r$ is fixed, each coordinate is either
a variable or a constant from the finite set $[N]$, and there are at most $r$ distinct variables.
Each template $\pi$ induces a ``coloring''
\[\chi_\pi \colon \binom{R}{s(\pi)} \to \NN\]
defined by $\chi_\pi(X)=G(\pi(X))$. (See \Cref{fig:template_coloring}.)
Thus, once $\pi$ is fixed, the output of $G$ on the tuple $\pi(X)$ is treated as the ``color'' of the set $X$.

\paragraph{A sufficient condition for the anti-closure property.}
The following observation explains why templates are useful.

\begin{claim}
    \label{claim:suffice_color}
    Let $L \subseteq \NN$.
    Suppose that for every $X \in \binom{R}{s(\pi)}$
    and every template $\pi \in \Pi$ whose fixed entries lie in $L$, we have
    \[X \cup \{\chi_\pi(X)\} \not\subseteq L.\]
    Then for every $x\in L^r$, we have $G(x)\notin L$.
\end{claim}

\begin{proof}
    Take any tuple $x=(x_1,\dots,x_r)\in L^r$.
    We encode $x$ by a template as follows.
    Every coordinate of $x$ that lies in $[N]$ is written as a fixed constant.
    All these fixed constants belong to $L$, since $x\in L^r$.
    The remaining distinct coordinates, which lie in $R$, are sorted increasingly and renamed
    as variables $y_1,\dots,y_s$.

    Applying this encoding to the arbitrary tuple $x$, we obtain a template $\pi$ and a set
    $X \subseteq R$ such that $\pi(X) = x$.
    Moreover, every element of $X$ is one of the coordinates of $x$,
    so since $x\in L^r$ we have $X \subseteq L$.
    If also $G(x)\in L$, then
    \[\chi_\pi(X) = G(\pi(X)) = G(x) \in L,\]
    and therefore
    \[X \cup \{\chi_\pi(X)\} \subseteq L,\]
    contradicting the hypothesis.
    Hence $G(x) \notin L$.
\end{proof}

Therefore, from now on our goal is to construct an infinite language $L \in \SC_k$ satisfying
\[ X \cup \{\chi_\pi(X)\} \not \subseteq L \qquad
\text{for every } X \in \binom{R}{s(\pi)} \text{ and } \pi \in \Pi\text{ with fixed entries in }L.\]

\paragraph{Canonicalizing the colorings.}
The colorings $\chi_\pi$ may initially behave arbitrarily.
We now use the Erd\H{o}s--Rado Canonical Ramsey Theorem to find an infinite set
$M\subseteq R$ on which all of these colorings have a certain canonical behavior.

\begin{theorem}[Restatement of Theorem I in~\cite{ER50}]
    \label{thm:erdos_rado}
    Let $m \ge 1$ and $V$ be a countably infinite, totally ordered set.
    Let $\chi \colon \binom{V}{m} \to \NN$ be any coloring of the size $m$
    subsets of $V$ with a possibly infinite number of colors.
    There exists an infinite set $M \subseteq V$ on which $\chi$ is \emph{canonical},
    i.e., either
    \begin{enumerate}
        \item there exists a constant color $c \in \NN$ such that $\chi(x) = c$ for all $x \in \binom{M}{m}$, or
        \item there exists a nonempty set $D \subseteq [m]$ and an \emph{injective} map
        $\Gamma \colon \binom{M}{\abs{D}} \to \NN$ such that for any $X = \{x_1 < \dots < x_m\} \in \binom{M}{m}$,
        we have \[\chi(X) = \Gamma(\{x_i \mid i \in D\}).\]
    \end{enumerate}
\end{theorem}
To interpret the above theorem, if some set $M$ satisfies the second condition
with a corresponding set of indices $D = \{d_1, \dots, d_{\abs{D}}\} \subseteq [m]$,
then the color $\chi(X)$ of any set $X = \{x_1 < \dots < x_m\} \in [M]^m$ is uniquely determined by the subset
$\{x_{d_1}, x_{d_2}, \dots, x_{d_{\abs{D}}}\}$.
In particular, the color $\chi(X)$ is equal to $\Gamma(\{x_{d_1}, x_{d_2}, \dots, x_{d_{\abs{D}}}\})$.
Furthermore, if there is another set $Y = \{y_1 < \dots < y_m\} \in [M]^m$
such that $\{x_{d_1}, \dots, x_{d_{\abs{D}}}\} \neq \{y_{d_1}, \dots, y_{d_{\abs{D}}}\}$,
then the colors $\chi(X)$ and $\chi(Y)$ must be different.

We may iteratively apply \Cref{thm:erdos_rado} for each $\pi \in \Pi$ to obtain an infinite set $M \subseteq R$
such that every $\chi_\pi$ is canonical on $M$.
We formalize this argument below.

\begin{lemma}
    \label{lem:ramsey_set}
    For any $N, R = \NN \setminus [N]$ and associated set of colorings $\{\chi_{\pi}\}_{\pi \in \Pi}$,
    there exists an infinite set $M \subseteq R$ such that every coloring $\chi_{\pi}$ is canonical.
\end{lemma}
\begin{proof}
    We will iterate through the colorings to build $M$.
    Let $M_0 = R$ be the initial set of candidate elements,
    and arbitrarily label the colorings $\chi_{\pi_1}$, \dots, $\chi_{\pi_p}$.
    Assume inductively that we have an infinite set $M_i \subseteq \NN \setminus [N]$
    such that $\chi_{\pi_{1}}$, \dots, $\chi_{\pi_{i}}$ are all canonical on $M_i$.
    Since $M_i$ is infinite, we can apply \Cref{thm:erdos_rado} to obtain an infinite set $M_{i+1} \subseteq M_i$
    on which $\chi_{\pi_{i+1}}$ is canonical.
    Because $M_{i+1} \subseteq M_i$, all of the previous colorings remain canonical on $M_{i+1}$.
    Thus, $M = M_{p}$ is the desired set.
\end{proof}

Thus, for every $\pi \in \Pi$, one of the following holds on $M$:
\begin{enumerate}
    \item $\chi_\pi$ is constant. In this case, write the constant value as $c_\pi$.
    \item $\chi_\pi$ is non-constant canonical.
    In this case, there is a nonempty set of relevant coordinates $D_\pi$ and an injective map
    \[\Gamma_\pi \colon \binom{M}{\abs{D_\pi}}\to \NN\]
    such that the value of $\chi_\pi(X)$ is determined by the subtuple of $X$ in the positions indexed by $D_\pi$.
\end{enumerate}

In the non-constant case, since $\Gamma_\pi$ is injective,
each output value has at most one preimage under $\Gamma_\pi$.
This injectivity is the key property used by the forbidden-set construction below.

\paragraph{Choosing the seed set $Q$.}
We next choose a seed set $Q = \{q_1, \dots, q_k, q_{k+1}\} \subseteq [N]$
satisfying the properties in the following lemma.
\begin{lemma}
    \label{lem:Q}
    For sufficiently large $N$, there exists a set $Q = \{q_1, \dots, q_{k+1}\} \subseteq [N]$ such that
    \begin{enumerate}
        \item \label{item:seed_sum}
        $\sum_{i=1}^k q_i=q_{k+1}$.
        \item \label{item:seed_no_G}
        There is no tuple $x\in Q^r$ such that $G(x)\in Q$.
        \item \label{item:seed_no_constant}
        If $\chi_\pi$ is constant on $M$ and all fixed entries of $\pi$ lie in $Q$, then
        $c_\pi\notin Q$.
    \end{enumerate}
\end{lemma}
\begin{proof}
    We show that a seed set $Q$ satisfying \Cref{item:seed_sum,item:seed_no_G,item:seed_no_constant}
    exists for sufficiently large $N$.
    In the following asymptotic notation, we treat $k$ as a constant and $N$ as the variable.
    First, we claim there are $\Omega(N^k)$ choices of $Q$ satisfying \Cref{item:seed_sum}.
    Choose distinct $q_1,\dots,q_k \le N/(2k)$ freely, and then set $q_{k+1}=\sum_{i=1}^k q_i$.
    For these choices, $q_{k+1} \le N/2$, and for most choices all elements are distinct.
    Thus the number of candidate seed sets is $\Omega(N^k)$.

    Now consider only the candidate sets that satisfy \Cref{item:seed_sum}.
    We show that only $O(N^{k-1})$ of such candidates
    do not satisfy \Cref{item:seed_no_G} or \Cref{item:seed_no_constant}.

    First consider violations of \Cref{item:seed_no_G}.
    Fix an input tuple $x\in [N]^r$ containing $s$ distinct elements, and let
    \[S_x = \{\text{entries of } x\}\cup\{G(x)\}.\]
    Recall that we assumed the algorithm always output an unseen string.
    Thus, $G(x)$ is not one of the entries of $x$, and we have $\abs{S_x} = s+1$.
    The number of seed sets $Q$ satisfying \Cref{item:seed_sum} and containing this particular fixed
    set $S_x$ is at most $O(N^{k-s-1})$.
    This is because after fixing the $s+1$ elements of $S_x$, we only need to choose the
    remaining $k-s$ elements of the size-$(k+1)$ set $Q$.
    The choice of the $k-s$ elements is subject to the linear equation in \Cref{item:seed_sum},
    which removes one degree of freedom, leading to $O(N^{k-s-1})$ choices.

    There are $O(N^s)$ tuples $x\in[N]^r$ with exactly $s$ distinct entries.
    Therefore, for this fixed value of $s$, the number of seed sets not satisfying
    \Cref{item:seed_no_G} is at most $O(N^s) \cdot O(N^{k-s-1}) = O(N^{k-1})$.
    Since $s \le k$ and $k$ is a constant, the total number of seed sets discarded due to violation of
    \Cref{item:seed_no_G} is $O(sN^{k-1}) = O(N^{k-1})$.

    The same counting argument handles \Cref{item:seed_no_constant}.
    Fix a template $\pi$ whose fixed entries contain exactly $s$ distinct constants from $[N]$,
    and suppose that $\chi_\pi$ is constant on $M$ with value $c_\pi$.
    Since the algorithm must always output an unseen string,
    the constant $c_{\pi}$ must not be one of the fixed entries of $\pi$.
    Thus, let $S_{\pi}$ be the size-$(s+1)$ set containing the fixed entries of $\pi$ along with $c_\pi$.
    The number of seed sets $Q$ containing $S_{\pi}$ and satisfying the linear equation
    in \Cref{item:seed_sum} is $O(N^{k-s-1})$.
    The number of templates whose fixed entries contain exactly $s$ distinct constants is $O(N^s)$.
    Hence, for this value of $s$, the number of seed sets not satisfying
    \Cref{item:seed_no_constant} is $O(N^{k-1})$.
    Summing over the possible values of $s$, the number of seed sets violating
    \Cref{item:seed_no_constant} is also $O(N^{k-1})$.

    Thus there are $\Omega(N^k)$ candidate seed sets satisfying \Cref{item:seed_sum} and only $O(N^{k-1})$
    of these do not satisfy \Cref{item:seed_no_G} or \Cref{item:seed_no_constant}.
    For sufficiently large $N$, at least one good seed set satisfies all three of
    \Cref{item:seed_sum,item:seed_no_G,item:seed_no_constant}.
\end{proof}

For the rest of the proof, fix $N$ to be sufficiently large and arbitrarily set $Q$
to satisfy the conditions in \Cref{lem:Q}.

\paragraph{Constructing the infinite language.}
We now build $L = Q \cup \{y_1, y_2, \dots\}$ by choosing each $y_i$ from the infinite Ramsey set
$M \subseteq R$ given by \Cref{lem:ramsey_set}.

The construction proceeds iteratively, where we choose a new element $y_i$ in each stage.
The procedure maintains a finite forbidden set $F_i$,
which contains elements that we are not allowed to add in the future.
The reason for forbidding an element is that adding it would create a set
$X \cup \{\chi_\pi(X)\}$ fully contained in the language $L$,
i.e., adding the element would violate the anti-closure property.

There are two ways a new element can create such a bad configuration:
\begin{itemize}
    \item \textbf{The new element is the output.}
    Some set $X$ is already present in $L$, and adding the new element $y$ would make
    $y=\chi_\pi(X)$.
    To prevent this, whenever a set $X$ enters the language, we forbid its future output
    $\chi_\pi(X)$.

    \item \textbf{The new element is part of the input.}
    Some output $x$ is already present in the language, and adding the new element $y$ would
    complete the input set $X$ with
    $\chi_\pi(X)=x$.
    To prevent this, whenever an output value $x$ enters the language, we forbid the unique
    input elements that could map to $x$ under the canonical map $\Gamma_\pi$.
\end{itemize}

Formally, initialize $L_0 = Q$.
Let $F_0$ contain
\begin{enumerate}
    \item every constant color $c_\pi$ for every template $\pi$ that is constant on $M$; and
    \item for every non-constant canonical $\chi_\pi$ and every $x\in Q$, all elements of
    $\Gamma_\pi^{-1}(x)$, if this inverse image exists.
\end{enumerate}
Since there are finitely many templates and $Q$ is finite, the set $F_0$ is finite.

Now suppose $L_{i-1}$ and $F_{i-1}$ have been defined.
Choose $y_i = \min(M\setminus F_{i-1})$, and set $L_i = L_{i-1}\cup\{y_i\}$.
We then define $F_i$ from $F_{i-1}$ by adding the following elements.
We first always add $y_i$ to $F_i$.
Then for every non-constant canonical coloring $\chi_\pi$,
\begin{enumerate}
    \item if there exists a set $Z\in \binom{M}{\abs{D_\pi}}$ such that $\Gamma_\pi(Z)=y_i$,
    add every element of $Z$ to $F_i$;
    \item for every $Z \in \binom{L_i \setminus Q}{\abs{D_\pi}}$, add $\Gamma_\pi(Z)$ to $F_i$.
\end{enumerate}
The first update prevents future elements from completing an input whose output is the newly added element $y_i$.
The second update prevents future outputs of inputs that are already present in $L_i$.

At every step, only finitely many elements are added to $F_i$:
there are finitely many templates, each inverse image is either empty or finite, and $L_i$ is finite.
Since $M$ is infinite, there is always some element of $M \setminus F_{i-1}$ to choose as $y_i$.

Finally, define $L = \bigcup_{i \ge 0} L_i$.
The language $L$ is infinite because one new element of $M$ is added at each step.
Also $Q\subseteq L$, and $Q$ satisfies $\sum_{i=1}^k q_i=q_{k+1}$, so $L \in \SC_k$.

\paragraph{Verifying that $G$ fails on $L$.}
It remains to prove that $X \cup \{\chi_\pi(X)\} \not \subseteq L$
for every $X\in\binom{M}{s(\pi)}$ and every template $\pi$ whose fixed entries lie in $Q$.
By \Cref{claim:suffice_color}, this implies that $G(x)\notin L$ for every $x\in L^r$.

We prove the following invariant by induction on $i$:
\begin{lemma}
    \label{lem:anti_closure}
    For every $i$, it holds that $X \cup \{\chi_\pi(X)\} \not \subseteq L_i$ for every $X \in \binom{M}{s(\pi)}$
    and every template $\pi$ whose fixed entries lie in $Q$.
\end{lemma}
\begin{proof}
    For $i=0$, we have $L_0=Q$.
    If $X\subseteq M$, then $X$ is disjoint from $Q$, unless $X=\emptyset$.
    Thus the only possible violation at the seed stage would come from an input tuple using
    only elements of $Q$, or from a constant color lying in $Q$.
    These are ruled out by the defining properties of $Q$.

    Now assume the invariant holds for $L_{i-1}$.
    Let $y_i$ be the new element added at step $i$.
    Suppose, toward contradiction, that there exist $\pi$ and $X$ such that
    $X\cup\{\chi_\pi(X)\}\subseteq L_i$.
    By the induction hypothesis, this set was not fully contained in $L_{i-1}$.
    Therefore the new element $y_i$ must be involved in the violation.
    There are two cases.

    \paragraph{Case 1: $y_i=\chi_\pi(X)$.}
    Here the new element is the output of an input set $X$.

    The coloring $\chi_\pi$ cannot be constant on $M$, because all constant colors were placed in $F_0$,
    and the construction never chooses an element from the forbidden set.
    Thus $\chi_\pi$ is non-constant canonical.

    Let $Z\subseteq X$ be the sub-configuration in the coordinate positions $D_\pi$ that determines the color.
    Then \[\Gamma_\pi(Z)=\chi_\pi(X)=y_i.\]
    Since $X \cup \{y_i\}\subseteq L_i$ and $y_i$ is the only element added at step $i$,
    all elements of $X$, and hence all elements of $Z$, were already in $L_{i-1}$.

    But then at the previous stage, when the elements of $Z$ were already present,
    the construction would have added $\Gamma_\pi(Z) = y_i$ to the forbidden set.
    Thus $y_i \in F_{i-1}$, contradicting the choice $y_i \in M \setminus F_{i-1}$.

    \paragraph{Case 2: $y_i\in X$.}
    Here the new element is part of the input set.
    Let $x = \chi_\pi(X)$.
    Since $X \cup \{x\}\subseteq L_i$ and the only new element is $y_i\in X$,
    we have $x \in L_{i-1}$.

    Again $\chi_\pi$ cannot be constant on $M$,
    since its constant value would lie outside $Q$ by \Cref{lem:Q} and belong to $F_0$.
    Thus $\chi_\pi$ is non-constant canonical.
    Let $Z\subseteq X$ be the sub-configuration in the coordinate positions $D_\pi$.
    Then $\Gamma_\pi(Z) = x$.
    Because $\Gamma_\pi$ is injective, there is at most one such set $Z$.

    Consider the stage $j$ at which $x$ first entered the language.
    In that stage, the construction added every element of $\Gamma_\pi^{-1}(x)$ to the forbidden set.
    Furthermore, there was some element of $\Gamma_\pi^{-1}(x)$ not yet in the language $L_j$.
    Indeed, if all elements of $\Gamma_\pi^{-1}(x)$ were present before $x$ was added,
    then the second update rule would have already forbidden $x$ when the last
    element of $\Gamma_\pi^{-1}(x)$ was added.
    Thus, there is an element of $\Gamma_\pi^{-1}(x)$ not in $L_j$.
    Such an element is forbidden, so it cannot enter $L_i$,
    contradicting that $X \cup \{\chi_\pi(X)\} \subseteq L_i$.

    Since both cases lead to contradictions, the invariant holds for $L_i$.
\end{proof}

Finally, suppose for contradiction that some $X \cup \{\chi_\pi(X)\}$ is contained in the final language $L$.
Since this set is finite, all its elements already appear in some finite stage $L_i$.
That contradicts \Cref{lem:anti_closure}.
Therefore, $X\cup\{\chi_\pi(X)\}\not\subseteq L$ for every $X$ and every template $\pi$ whose fixed entries lie in $Q$.

By \Cref{claim:suffice_color}, we conclude that $G(x)\notin L$ for every $x\in L^r$.
Thus $G$ fails on the language $L \in \SC_k$, contradicting the assumption that $G$ actively
$r$-generates $\SC_k$, where $r = k-1$.
This completes the proof of \Cref{lem:unif_not_pos}.

Combining \Cref{lem:unif_pos,lem:unif_not_pos} gives the proof for \Cref{thm:unif_sep}.

%% file: active_proofs.tex
\begin{proof}[Proof of \Cref{lem:unif_gen_first}]
    Let $G \colon U^{k} \to U$ satisfy the conditions in the lemma,
    and let $K = \{y_1 < y_2 < \dots \} \in \SC$ be an arbitrary target language.
    We will define a new algorithm $G' \colon U^{\star} \to U$ that actively $k$-generates for $\SC$.
    The algorithm and adversary enumeration will be similar to the ones in the proof of \Cref{thm:active_limit}.
    However, the first stage will now start at time $k+1$, and the algorithm
    will output the correct string $G(x_1, x_2, \dots, x_{k})$ during the first stage.
    This allows the algorithm to output correct strings for all times $t \ge k$.

    We now formally describe the algorithm.
    For any time $t < k$, we set $G'$ to output an arbitrary string.
    For any time $t \ge k$ and sequence of adversary strings $x_1$, $x_2$, \dots, $x_t$, define
    \[D_t = \{j \in \{k+1, \dots, t\} \mid x_{j} < x_{j-1}\}.\]
    For any time $t \ge k$, if $D_t = \emptyset$, the algorithm outputs
    $G'(x_1, \dots, x_t) = G(x_1, \dots, x_k)$.
    Otherwise, let $D_t = \{d_1 < d_2 < \dots < d_m\}$, and set $d_0 = k$.
    The algorithm outputs
    $G'(x_1, \dots, x_t) = d_m - d_{m-1} - 1$.

    We now show that there exists an adversary enumeration for which $G'$ generates correctly
    for all times $t \ge k$.
    As in the proof of \Cref{thm:active_limit}, the adversary will proceed over an infinite number
    of stages where the adversary signals a single new string to the algorithm in each stage.

    Stage $0$ is special and occurs during the first $k$ time steps.
    By assumption, there exists a partial enumeration $x_1$, $x_2$, \dots, $x_k$ of $K$
    such that $G(x_1, \dots, x_k) \in K \setminus \{x_1, \dots, x_k\}$.
    Thus, for the first $k$ time steps, the adversary exactly outputs the strings $x_1$, $x_2$, \dots, $x_k$,
    and we say that the adversary signaled the string $s_0 = G(x_1, \dots, x_k)$ during stage $0$.

    Let $E_0 = \{x_1, \dots, x_k\}$ be the set of strings that have been enumerated,
    and let $A_0 = E_0 \cup \{s_0\}$.
    Immediately after the end of any stage $i$, let $A_i = E_i \cup \{s_i\}$ where
    $E_i$ is the set of strings enumerated by the adversary up to that time.
    Suppose inductively that stages $0$ through $i-1$ have been completed for some $i \ge 1$.
    In stage $i$, we will signal the string $s_i = \min(K \setminus A_{i-1})$.

    We choose $s_i$ distinct strings $r_{i, 1} < r_{i, 2} < \dots < r_{i, s_i}$
    from $K \setminus (A_{i-1} \cup \{s_i\})$
    such that $r_{i, 1} > \max(A_{i-1} \cup \{s_i\})$.
    The adversary outputs exactly the strings
    $r_{i, 1}$, $r_{i, 2}$, \dots, $r_{i, s_i}$, followed by the single string $s_{i-1}$.
    That is, the adversary outputs $s_i$ increasing strings, followed by the string $s_{i-1}$,
    which is smaller than any other string output in this stage.

    Let $d_i$ be the time that stage $i$ ends.
    We have by construction that $d_i = d_{i-1} + s_i + 1$.
    Thus for any time $t \ge k$ with $d_i \le t < d_{i+1}$,
    the algorithm will output the signal $s_i$, which is guaranteed to be an unseen string from $K$.
    Finally, it is clear that the adversary has no repetitions,
    and the choice of $s_i$ to be the minimum integer from $K \setminus A_{i-1}$
    ensures that every string in $K$ is eventually enumerated.
\end{proof}

%% file: active_identification.tex
We now introduce the setting of active identification.
In this setting, we assume that the language collection is countable,
and that the languages in the collection are explicitly indexed so that $\SC = \{L_1, L_2, \dots\}$.
The adversary then secretly selects a target language $K \in \SC$
and the goal of the algorithm is to output an index $j$ such that $K = L_j$.
Thus, we now consider the generator to be an algorithm $G \colon U^\star \to \NN$.

\begin{definition}[Active $k$-identification]
    Let $k \in \NN$.
    A generator $G$ \emph{actively $k$-identifies} a language collection $\SC = \{L_1, L_2, \dots\}$
    if for every language $K \in \SC$, there exists an enumeration $x_1, x_2, \dots$ of $K$ such that for all $t \ge k$,
    the output $G(x_1, \dots, x_t)$ is an index $j$ such that $K = L_j$.

    We say that $\SC$ is \emph{actively $k$-identifiable}
    if there exists a generator that actively $k$-identifies $\SC$.
\end{definition}

We now prove that every countable collection is $1$-identifiable.

\begin{theorem}
    \label{thm:active_ident}
    Every countable collection is actively $1$-identifiable.
\end{theorem}
\begin{proof}[Proof of \Cref{thm:active_ident}]
    Let $\SC$ be an arbitrary countable collection, and let the languages
    in $\SC$ be indexed by $L_1$, $L_2$, \dots.
    We will associate with each language $L_i$ a unique signal string $s_i \in L_i$.
    Then, for any target language $K$, the adversary will simply output the signal string associated with $K$,
    allowing the algorithm to identify $K$.

    We now describe how to inductively construct the signal strings.
    For the base case, we set $s_1$ to be the smallest integer in $L_1$.
    Now assume inductively that we have set $s_1$, $s_2$, \dots, $s_j$ for some $j$.
    Furthermore, inductively assume that $s_1 < s_2 < \dotsb < s_j$ and $s_i \in L_i$
    for each $i \le j$.
    We set $s_{j+1}$ to be the smallest integer in $L_{j+1}$ that is greater than $s_j$.
    Since $L_{j+1}$ is infinite, such an integer must exist.
    We also have $s_j < s_{j+1}$ and $s_{j+1} \in L_{j+1}$,
    fulfilling the inductive hypothesis.
    Thus, we have constructed an infinite sequence of strings $s_1 < s_2 < \dotsb$
    such that $s_i \in L_i$ for each $i$.

    Let the target language be $L_k$ for some arbitrary $k$.
    At the first time-step, the adversary outputs $x_1 = s_k$.
    Since the signals $s_i$ are increasing, there is a unique signal that is equal to $s_k$.
    Thus, the algorithm can successfully identify the integer $k$ in time $1$.
    After identifying $k$, the algorithm ignores all later examples from the adversary and continues to output this same index.
\end{proof}

This result also implies that every countable collection is actively $1$-generatable
without repetition, since the algorithm can generate arbitrary unseen strings from the language it has identified.

%% file: active_generation_density.tex
We start by introducing basic definitions about density of generation.
These are adopted from~\cite{KW25}.

\subsection{Density Notions in Language Generation}

Similar to the setting of neutral generation, the notion of density of generation requires
a total ordering $\prec$ on the universe $U$.
Let $L$ and $L'$ be two languages of $U$
and let the strings of $L'$ be listed in order according to $\prec$
as $L' = \{\ell'_1, \ell'_2, \ell'_3, \dots\}$.
The (asymptotic) lower density of $L$ in $L'$ is
\[\mu_{\text{low}}(L, L') = \liminf_{n \to \infty} \frac{\abs{L \cap \{\ell'_1, \ell'_2, \dots, \ell'_n\}}}{n}.\]
We define the breadth of generation in terms of the density of the algorithm's outputs
within the target language $K$.
For any adversary enumeration $E = \{x_1, x_2, x_3, \dots\}$ and algorithm $G$,
let $O(E, G) = \{z_1, z_2, z_3, \dots\}$ be the set of strings that the algorithm ever outputs
when given the enumeration $E$.

\cite{KW25} defines two notions of density, but we focus on the stronger notion of lower density.
In the adversarial case, an algorithm $G$ generates in the limit with lower density $\alpha$
if for \emph{every} language $K$ and enumeration $E$ of $K$, the algorithm generates in the limit
and satisfies $\mu_{\text{low}}(O(E, G), K) \ge \alpha$.
In the active setting, we say that an algorithm $G$ generates in the limit with lower density $\alpha$
if for every language $K$, there \emph{exists} some enumeration $E$ of $K$ where
the algorithm eventually generates correctly and satisfies the lower density requirement.

\begin{definition}
    For any $\alpha \in [0, 1]$, an algorithm $G$ actively generates in the limit with lower density $\alpha$
    if for every target language $K \in \SC$ there
    exists an adversary enumeration $E = \{x_1, x_2, x_3, \dots\}$ of $K$ such that
    \begin{enumerate}
        \item there exists a finite time $\tst$ where $G(x_1, \dots, x_t) \in K \setminus \{x_1, \dots, x_t\}$
        for all $t \ge \tst$, and
        \item $\mu_{\text{low}}(O(E, G), K) \ge \alpha$.
    \end{enumerate}
\end{definition}

We note that in the above definition, there must exist a single enumeration $E$ of $K$
where both the correctness and density requirements are simultaneously satisfied.

\subsection{Density of Active Generation in the Limit}

We now extend \Cref{thm:active_limit} to show that
any collection can be actively generated in the limit with lower density $1$.

\begin{theorem}
    \label{thm:active_density_limit}
    Any (possibly uncountable) collection $\SC$ can be actively generated in the limit
    with lower density $1$.
\end{theorem}
\begin{proof}
    The proof closely follows the proof of \Cref{thm:active_limit} and
    we will use the same algorithm as in that proof.
    The only difference will be that we present a different adversary enumeration
    for which the algorithm generates with lower density $1$.

    As a quick summary, the algorithm in \Cref{thm:active_limit} considers the set of descent times
    $D_t = \{j \in \{2, \dots, t\} \mid x_{j} < x_{j-1}\}$ at which
    the adversary's output is smaller than its previous output.
    The algorithm then looks at the last two descent times $d_{m-1}$ and $d_m$, and outputs $d_m - d_{m-1} - 1$.
    The adversary signals strings to the algorithm in rounds, where each round signals a single new string
    and is terminated by a descent.

    We will use the same strategy in this proof.
    However, we will now have a set $S$ with lower density $1$ in $K$ that will contain all the signal strings
    that the adversary signals to the algorithm.
    The remaining density $0$ set $F = K \setminus S$ will be used by the adversary
    to communicate the signal strings to the algorithm.
    This will result in the algorithm outputting all of the strings in $S$, which has lower density $1$ in $K$.

    More formally, fix an arbitrary target language $K = \{y_1 < y_2 < \dotsb\} \in \SC$
    and fix the algorithm to be identical to the one in \Cref{thm:active_limit}.
    Let $F = \{y_{2^j} \mid j \ge 0\}$ and let $S = K \setminus F = \{s_1 < s_2 < \dotsb\}$.
    The set $S$ has lower density $1$ in $K$, since for every $n \in \NN$, we have
    \[
        \frac{\abs{S \cap \{y_1, \dots, y_n\}}}{n}
        \ge 1 - \frac{1 + \floor{\log_2 n}}{n}.
    \]
    We will signal the strings in $S$, and use the sparse set $F$ only as padding.

    Choose disjoint finite padding blocks $P_1$, $P_2$, \dots\ from $F$ as follows.
    The first block $P_1$ has size $s_1+1$ and contains the $s_1 + 1$ smallest elements from $F$.
    For $i \ge 2$, the block $P_i$ has size $s_i$, and contains the $s_i$ smallest elements
    of $F$ that do not already belong to a previous block $P_j$.
    By induction, every element of $P_i$ is larger than $s_{i-1}$,
    and we have $F = \bigcup_{i=1}^{\infty} P_i$.

    The adversary enumeration is defined by stages.
    In stage $1$, the adversary presents the elements of $P_1 \setminus \{y_1\}$ in increasing order,
    followed by $y_1$.
    In each stage $i \ge 2$, the adversary presents the elements of $P_i$ in increasing order,
    followed by $s_{i-1}$.
    By the choice of the blocks, descents occur exactly at the last output string during each stage.
    By the descent calculation from \Cref{thm:active_limit}, after stage $i$ ends and until stage $i+1$ ends,
    the generator outputs $s_i$.
    The string $s_i$ is first presented at the end of stage $i+1$.
    Hence the generator is correct at every time after stage $1$ ends.

    The sequence has no repetitions and enumerates all of $K$.
    Indeed, the blocks $P_i$ are disjoint and cover $F$,
    while each string $s_i \in S$ appears exactly once at the end of stage $i+1$.
    Let $E$ be the constructed enumeration.
    Since the generator outputs every signal $s_i$, we have $S \subseteq O(E,G)$.
    Therefore $\mu_{\mathrm{low}}(O(E,G),K) \ge \mu_{\mathrm{low}}(S,K) = 1$.
    Thus the generator from \Cref{thm:active_limit} actively generates $\SC$ in the limit
    with lower density $1$.
\end{proof}

\subsection{Density of Active $k$-Generation}

We now provide a complementary result for the setting of active uniform generation.
The proof combines the ideas in \Cref{lem:unif_gen_first} and \Cref{thm:active_density_limit}.

\begin{theorem}
    \label{thm:active_density}
    If a collection $\SC$ is actively $k$-generatable,
    then $\SC$ is actively $k$-generatable with lower density $1$.
\end{theorem}
\begin{proof}
    If a collection $\SC$ is actively $k$-generatable,
    then there exists a function $G \colon \NN^k \to \NN$ that satisfies the hypothesis in \Cref{lem:unif_gen_first}.
    We use exactly the same algorithm $G'$ that is constructed from $G$ in \Cref{lem:unif_gen_first}.
    Thus, after the first $k$ examples, $G'$ uses the same descent-time signaling mechanism as in
    \Cref{thm:active_limit}, with the initial signal $G(x_1, \dots, x_k)$.

    It remains to choose the adversary enumeration so that the signaled strings have lower density $1$.
    Fix an arbitrary target language $K = \{y_1 < y_2 < \dots\} \in \SC$.
    There exists an ordered partial enumeration $x_1$, $x_2$, \dots, $x_k$ of $K$ such that
    $s_0 = G(x_1, \dots, x_k) \in K \setminus \{x_1, \dots, x_k\}$.
    Let $A_0 = \{x_1, \dots, x_k\}$ and let $M = \max(A_0 \cup \{s_0\})$.
    For the first $k$ time steps, the adversary begins by presenting the prefix $x_1$, $x_2$, \dots, $x_k$.

    Now let $F = \{y_{2^j} \mid j \ge 0 \text{ and } y_{2^j} > M\}$
    and $S = K \setminus (A_0 \cup \{s_0\} \cup F) = \{s_1 < s_2 < \dots\}$.
    The set $S$ has lower density $1$ in $K$, since for every $n \in \NN$,
    \[
        \frac{\abs{S \cap \{y_1, \dots, y_n\}}}{n}
        \ge 1 - \frac{k + 2 + \floor{\log_2 n}}{n}.
    \]
    We will signal the strings in $S$, and use the sparse set $F$ only as padding.

    Similar to \Cref{thm:active_density_limit},
    we select disjoint finite padding blocks $P_1$, $P_2$, \dots\ from $F$.
    For each $i \ge 1$, choose $P_i$ to have size $s_i$, and contain the $s_i$ smallest elements
    of $F$ that do not already belong to a previous block $P_j$.
    By induction, every element of $P_i$ is larger than $s_{i-1}$,
    and we have $F = \bigcup_{i=1}^{\infty} P_i$.

    The adversary enumeration is now defined by stages after the first $k$ examples.
    In stage $i \ge 1$, the adversary presents the elements of $P_i$ in increasing order,
    followed by $s_{i-1}$.
    Since $F$ lies above $M$ and $S$ is increasing,
    the first element of each block is larger than the last string of the previous stage.
    Also, every element of $P_i$ is larger than $s_{i-1}$,
    so the final string $s_{i-1}$ creates a descent.
    Thus the only descent in stage $i$ occurs at its final string.
    By the descent calculation from \Cref{lem:unif_gen_first},
    the generator outputs $s_0$ before stage $1$ ends,
    and after stage $i$ ends and until stage $i+1$ ends, the generator outputs $s_i$.
    The string $s_0$ is first presented at the end of stage $1$,
    and the string $s_i$ is first presented at the end of stage $i+1$.
    Hence the generator is correct at every time $t \ge k$.

    The sequence has no repetitions and enumerates all of $K$.
    Indeed, the prefix enumerates $A_0$,
    the blocks $P_i$ are disjoint and cover $F$,
    the string $s_0$ appears at the end of stage $1$,
    and each string $s_i \in S$ appears exactly once, at the end of stage $i+1$.
    Let $E$ be the constructed enumeration.
    Since the generator outputs every signal $s_i$, we have $S \subseteq O(E,G')$.
    Therefore $\mu_{\mathrm{low}}(O(E,G'),K) \ge \mu_{\mathrm{low}}(S,K) = 1$.
    Thus $G'$ actively $k$-generates $\SC$ with lower density $1$.
\end{proof}